\documentclass[]{amsart}
\usepackage{float}
\usepackage{enumerate, enumitem, amsmath,amsthm,amssymb,mathrsfs,color,chemarrow}

\usepackage{marginnote}
\usepackage{amssymb} 
\usepackage{multirow}
 
\usepackage[colorlinks,linkcolor=blue]{hyperref}
\usepackage[nameinlink]{cleveref}
\usepackage{tikz}
\usetikzlibrary{decorations.pathreplacing, calligraphy}
\usetikzlibrary{trees}
\usetikzlibrary{arrows,fit,backgrounds}
\usetikzlibrary{decorations}
\usetikzlibrary{arrows.meta}
\usepackage{amssymb,latexsym}
\theoremstyle{plain}
\usepackage{ragged2e}
\newtheorem{theorem}{Theorem}
\newtheorem{corollary}{Corollary}

\newtheorem{proposition}{Proposition}

\theoremstyle{definition}
\newtheorem{example}{Example}

\theoremstyle{definition}

\theoremstyle{remark}

\numberwithin{equation}{section}
\usetikzlibrary{fadings, positioning, arrows.meta}	
\usepackage [ all ]{xy}
 \usepackage{pst-all,ragged2e}
    \usepackage{footnote, xcolor}
    \makesavenoteenv{tabular}
      \usepackage[none]{hyphenat}
  \usepackage{bm, enumitem, tabularray, rotating, tablefootnote, setspace}

\title[Instability in constrained school choice]{Instability in constrained school choice}
\author[Arribillaga, Neme, and Torres-Mart\'{\i}nez]{R. Pablo Arribillaga, Pablo Neme, and Juan Pablo Torres-Mart\'{\i}nez}
\begin{document}
\date{December, 2026\vspace{0,3cm} \\
\noindent R. Pablo Arribillaga (rarribi@unsl.edu.ar)\\ 
Instituto de Matem\'atica Aplicada San Luis (UNSL–CONICET) \\ Departamento de Matem\'atica, Universidad Nacional de San Luis, San Luis, Argentina \vspace{0.3cm} \\ 
Pablo Neme (paneme@unsl.edu.ar)\\ 
Instituto de Matem\'atica Aplicada San Luis (UNSL–CONICET) \\ Departamento de Matem\'atica, Universidad Nacional de San Luis, San Luis, Argentina \vspace{0.3cm} \\ 
Juan Pablo Torres-Mart\'{\i}nez (juan.torres@fen.uchile.cl)\\
Department of Economics, Faculty of Economics and Business, University of Chile\medskip\medskip}
\thanks{We thank Gabriela J. Denis for her comments and
suggestions. R. Pablo Arribillaga and Pablo Neme acknowledge financial support from Universidad Nacional de San Luis through grant 03-2126, and from Consejo
Nacional de Investigaciones Científicas y Técnicas (CONICET) through grant PIP 112-200801-00655.}

\begin{abstract}  
We analyze how restricting the number of schools that students can list---a common policy in many admission systems worldwide---affects stability. We focus on $\kappa$-stable mechanisms, centralized protocols that implement stable assignments considering only the top $\kappa$ schools for each student. In contrast to comparisons based on individual or coalitional manipulability, we show that the school-optimal $\kappa$-stable mechanism (${\rm{DA}}^{\rm{S},\kappa}$) minimizes instability, whereas the student-optimal $\kappa$-stable mechanism (${\rm{DA}}^\kappa$)---the protocol most widely used to assign students to schools---maximizes it. Interestingly, at every preference profile, the students who can block ${\rm{DA}}^{\rm{S},\kappa}$ are those who can manipulate ${\rm{DA}}^\kappa$. Furthermore, under multiple comparison criteria, when there are more students than available seats, instability decreases as the number of schools that students can list increases, and every $\kappa$-stable mechanism outperforms the immediate acceptance mechanism and its truncated variants.\\


\end{abstract}
\maketitle
\thispagestyle{empty}

\section{Introduction}

We consider markets where a central authority must assign students to schools. 
In these contexts, stability is a basic requirement that ensures that---after assignments are made---no student prefers a school that either has available seats or admits someone with lower priority (Gale and Shapley (1962), Balinski and S\"onmez (1999), Abdulkadiro\u{g}lu and S\"onmez (2003)). In other words, stability guarantees non-wastefulness and avoids justified envy.
In classical school choice markets, among all stable protocols to assign students to schools, the student-proposing deferred acceptance mechanism, denoted by DA, is the only one that makes truthful preference reporting a dominant strategy for everyone (Dubins and Freedman (1981), Roth (1982), Alcalde and Barber\`a (1994)). Therefore, DA is the alternative to choose when the goal is to ensure stability without inducing students to misreport their preferences.

However, many school admission systems limit the number of institutions/programs that students can list in their reported preferences (Haeringer and Klijn (2009), Calsamiglia et al. (2010), Pathak and Sönmez (2013)). Limits of this kind have been used in several jurisdictions. For instance, in Newcastle, England, students could rank up to three schools when deferred acceptance was introduced in 2005, and up to four---out of more than 90 institutions---from 2010 onward. In the 2026–27 admission process, applicants can rank up to 12 institutions in Washington, D.C., from a pool of more than 200 public and public charter high schools, while eighth-grade applicants in Chicago can rank up to six selective-enrollment high schools and up to 20 general-choice programs. In Ghana, applicants could rank up to four choices in 2016 (Ajayi et al. (2026)), a limit that increased to eight for 2026. Many other school systems, such as Berlin, Hong Kong, Houston, London, Madrid, and Surrey, also impose a cap on the number of institutions a student can rank. These limits exist for several reasons, such as administrative simplicity or legacy design, and have effects on stability and incentives (Pathak and S\"onmez (2013), Bonkoungou and Nesterov (2025)). In particular, DA becomes susceptible to strategic manipulation and its stability with respect to true preferences is no longer guaranteed. 
Therefore, two key questions arise: how can we rank or at least compare constrained mechanisms by their degree of instability, and how do these rankings relate to strategic incentives?
In this paper, we address these questions by analyzing constrained school choice mechanisms and comparing them based on their instability. 

We focus on the family of $\kappa$-stable mechanisms, centralized procedures that select a stable matching of the problem in which only the top $\kappa$ schools for each student are considered. Within this family, two mechanisms play a central role: the student-optimal $\kappa$-stable mechanism, denoted by ${\rm{DA}}^\kappa$, and the school-optimal $\kappa$-stable mechanism, denoted by ${\rm{DA}}^{\rm{S},\kappa}$. The former applies DA to the truncated preference profile, while the latter applies the school-proposing deferred acceptance mechanism. Evidently, the outcome of a $\kappa$-stable mechanism is not necessarily stable with respect to true preferences, as a student might remain unassigned due to the limit on the number of schools considered to determine the matching. That is, there could exist a school that a student ranks below the top $\kappa$ and either has available seats or has admitted someone with a lower priority.

To compare mechanisms with respect to their instability, we can consider information about the set of blocking pairs, the set of schools that a blocking student can attain, and the preference profiles at which instabilities arise.  
For this reason, we study 13 comparison criteria, which we group into three families: ${\mathcal{F}}_A$, ${\mathcal{F}}_B$, and ${\mathcal{F}}_C$ (see \autoref{T1} and \autoref{F1} for a detailed description of these criteria and the relationships among the resulting comparisons).
The criteria in ${\mathcal{F}}_A$ look at instability at the preference profile level and compare mechanisms using information about the set of blocking pairs. These criteria are compatible with {\emph{ex-post}} evaluations, because they determine relationships that continue to hold after preferences are reported. 
The criteria in ${\mathcal{F}}_B$ look at instability from the point of view of each student and compare mechanisms considering the schools where a student could form a blocking pair with respect to her preferences. To some extent, these criteria are compatible with {\emph{ex-ante}} evaluations because they determine 
relationships that may be consistent with the comparisons that a student---who only knows her own preferences---would make. Finally, the criteria in ${\mathcal{F}}_C$ consider information about students who can block a mechanism or about the scenarios in which instability arises. Almost all criteria in this family use metrics that count either blocking students or preference profiles at which a mechanism is unstable. Given a comparison criterion $\geqslant_{\hbox{\tiny{u}}}$, the symbol $\boldsymbol{\Psi \geqslant_{\hbox{\tiny{{\bf{u}}}}} \Phi}$ indicates that {\bf{${\boldsymbol{\Psi}}$ is at least as unstable as ${\boldsymbol{\Phi}}$ under $\boldsymbol{\geqslant_{\hbox{\tiny{u}}}}$}}, while $\boldsymbol{\Psi >_{\hbox{\tiny{\bf{u}}}}\Phi}$ indicates that $\boldsymbol{\Psi}$ {\bf{is more unstable than $\boldsymbol{\Phi}$ under $\boldsymbol{\geqslant_{\hbox{\tiny{u}}}}$}}.\footnote{Hence, $\Psi >_{\hbox{\tiny{\bf{u}}}}\Phi$ if and only if $\Psi \geqslant_{\hbox{\tiny{u}}} \Phi$ and $\Phi \ngeqslant_{\hbox{\tiny{u}}} \Psi$. Notice that, $\Psi\geqslant_{\hbox{\tiny{u}}} \Phi \,\Rightarrow \, \Psi\geqslant_{\hbox{\tiny{u}}'} \Phi $ does not necessarily ensure that $\Psi >_{\hbox{\tiny{u}}} \Phi \,\Rightarrow \, \Psi >_{\hbox{\tiny{u}}'} \Phi $ (see \autoref{F1}).} 

As in Bonkoungou and Nesterov (2025), we consider a global notion of fairness that consider all school priority structures compatible with a given set of students, a given set of schools, and a distribution of schools' capacities.\footnote{These three characteristics of the school choice market are essential to define the preference domain and the set of feasible matchings, which in turn allow us to define mechanisms.} More precisely, ${\boldsymbol{\Phi}}$ {\bf{is fairer than ${\boldsymbol{\Psi}}$ under $\boldsymbol{\geqslant_{\hbox{\tiny{u}}}}$}} as long as $\Psi \geqslant_{\hbox{\tiny{{\bf{u}}}}} \Phi$ for every specification of school priority orders, and $\Psi >_{\hbox{\tiny{\bf{u}}}}\Phi$ in some school choice context. 

In our first result, we describe how instability arises within the class of $\kappa$-stable mechanisms (\autoref{PR1}).
We observe that only unassigned students can form a blocking pair for a $\kappa$-stable matching. Moreover, although the set of blocking students may depend on the $\kappa$-stable mechanism (\autoref{EX1}), a student who is unassigned only because of the limit on her list length---that is, an unassigned student who would get a seat in an unconstrained stable matching---blocks every $\kappa$-stable mechanism. Interestingly, when efficiency is improved without compromising $\kappa$-stability, the set of blocking pairs never gets smaller  (\autoref{PR2}). Essentially, if the set of students assigned to a school changes after an efficiency improvement that does not affect $\kappa$-stability, then the newly admitted students have a lower priority at this school than those who are no longer there (Roth and Sotomayor (1989)). This implies that those who were originally able to block will still be able to do so and that the chances of other unassigned students successfully blocking will increase.

Since truncating preferences only raises the position of the outside option, it does not change how students rank any pair of schools. 
Thus, the inverse relationship between efficiency and stability within the set of $\kappa$-stable mechanisms (see \autoref{PR2}), together with the Rural Hospital Theorem (Roth (1986)), allows us to show that the school-optimal $\kappa$-stable mechanism is {\emph{at most}} as unstable as any other $\kappa$-stable mechanism under every comparison criterion, while the student-optimal $\kappa$-stable mechanism is {\emph{at least}} as unstable as any other $\kappa$-stable mechanism (\autoref{TH0}).
Moreover, when there are more students than available seats, ${\rm{DA}}^{\kappa}$ is more unstable than ${\rm{DA}}^{\rm{S},\kappa}$ for some school priority orders and under every criterion in ${\mathcal{F}}_A\cup {\mathcal{F}}_C$ (\autoref{PR4}). As a consequence, ${\rm{DA}}^{\rm{S},\kappa}$---the ``student-worse" $\kappa$-stable mechanism---is more fair than ${\rm{DA}}^\kappa$ under every criterion in ${\mathcal{F}}_A\cup {\mathcal{F}}_C$ (\autoref{TH1}). Therefore,  in constrained school choice, the well-known incompatibility between stability and efficiency is observed even within the family of $\kappa$-stable mechanisms (see \autoref{EX1}).

{\small{
\begin{table}[t!]
\vspace{0.7cm}
\begin{tabular}{|l|lll|}
\hline  
\multicolumn{1}{|c}{}& \,{\bf Criterion}  \,\,\, \quad & {\bf{Meaning of $\boldsymbol{\Psi \geqslant_{\hbox{\tiny{u}}} \Phi}$}}  &   \\  

 \hline \hline 

 \multirow{6}{*}{${\mathcal{F}}_A  \vphantom{\raisebox{-0.2
ex}{\rule{0pt}{0cm}}} $} 

& \quad $\geqslant_{\hbox{\tiny{A1}}}  $  & 
  
\begin{minipage}{10.8cm}
\medskip
\linespread{1}\selectfont
{\small{At each preference profile, every blocking pair for $\Phi$ is a blocking pair for $\Psi$.}}\medskip
\end{minipage}

&
 
\\ \cline{2-4}

& \quad $\geqslant_{\hbox{\tiny{A2}}}  $  & 
  
\begin{minipage}{10.8cm}
\medskip
\linespread{1}\selectfont
{\small{At each preference profile, every student has at least as many blocking opportunities under $\Psi$ as under $\Phi$.}}\medskip
\end{minipage}

&
 
\\  \cline{2-4}

& \quad $\geqslant_{\hbox{\tiny{A3}}}  $  & 
  
\begin{minipage}{10.8cm}
\medskip
\linespread{1}\selectfont
{\small{At each preference profile, every student who blocks $\Phi$ also blocks $\Psi$.}}\medskip
\end{minipage}

&
 
\\  \cline{2-4}

& \quad $\geqslant_{\hbox{\tiny{A4}}}  $  & 
  
\begin{minipage}{10.8cm}
\medskip
\linespread{1}\selectfont
{\small{At each preference profile, there are as many blocking pairs for $\Psi$ as for $\Phi$. }}\medskip
\end{minipage}

&
 
\\  \hline

\multirow{6}{*}{${ \mathcal{F}}_B 
\vphantom{\raisebox{-0.2ex}{\rule{0pt}{0cm}}} $} 

& \quad $\geqslant_{\hbox{\tiny{B1}}}  $  & 
  
\begin{minipage}{10.8cm}
\medskip
\linespread{1}\selectfont
{\small{Given a student $i$ and her preferences, 
every school that $i$ could attain through blocking under $\Phi$, $i$ could also attain through blocking under $\Psi$.}}\medskip
\end{minipage}

&
 
\\ 

 \cline{2-4}

& \quad $\geqslant_{\hbox{\tiny{B2}}}  $  & 
  
\begin{minipage}{10.8cm}
\medskip
\linespread{1}\selectfont
{\small{Given a student $i$ and her preferences, $i$ has {\emph{ex-ante}} at least as many blocking opportunities under $\Psi$ as under $\Phi$.}}\medskip
\end{minipage}

&
 
\\  \cline{2-4}

& \quad $\geqslant_{\hbox{\tiny{B3}}}  $  & 
  
\begin{minipage}{10.8cm}
\medskip
\linespread{1}\selectfont
{\small{Given a student $i$ and her preferences, if $i$ never blocks $\Psi$, then she never blocks $\Phi$.}}\medskip
\end{minipage}

&
 
\\  \hline 

\multirow{10}{*}{${\mathcal{F}}_C 
\vphantom{\raisebox{-0.2
ex}{\rule{0pt}{0cm}}} $} 

& \quad $\geqslant_{\hbox{\tiny{C1}}}$  &  
  
\begin{minipage}{10.8cm}
\medskip
  
\linespread{1}\selectfont
{\small{At each preference profile, as many students can block $\Psi$ as $\Phi$.  
  
  }}\medskip

 \end{minipage}
 
 &
 
 \\  \cline{2-4}

& \quad $\geqslant_{\hbox{\tiny{C2}}} $  &  

   \begin{minipage}{10.8cm}
  \medskip
  
  \linespread{1}\selectfont
{\small{At each preference profile in which $\Phi$ is unstable so is $\Psi$. 
  }}\medskip

 \end{minipage}
 
&

\\  \cline{2-4}

& \quad $\geqslant_{\hbox{\tiny{C3}}} $  &  

   \begin{minipage}{10.8cm}
  \medskip
  
  \linespread{1}\selectfont
{\small{Given a student $i$ and her preferences, 
there are as many preference profiles at which $i$ can block $\Psi$ as preference profiles at which she can block $\Phi$.  \medskip
 }}
\end{minipage}

  &
 
 \\  \cline{2-4}

& \quad $\geqslant_{\hbox{\tiny{C4}}}  $  &  
  
\begin{minipage}{10.8cm}
\medskip
  
\linespread{1}\selectfont
{\small{Given a student $i$, 
there are as many preference profiles at which $i$ can block $\Psi$ as preference profiles at which she can block $\Phi$.

  }}\medskip

 \end{minipage}
 
 &
 
 \\  \cline{2-4}

& \quad $\geqslant_{\hbox{\tiny{C5}}}  $  & 
  
\begin{minipage}{10.8cm}
\medskip
\linespread{1}\selectfont
{\small{Assuming that all preference profiles are equiprobable, on average, as many students can block $\Psi$ as $\Phi$.}}\medskip
\end{minipage}

&
 
\\ \cline{2-4}

& \quad $\geqslant_{\hbox{\tiny{C6}}} $  &  
  
\begin{minipage}{10.8cm}
\medskip
  
\linespread{1}\selectfont
{\small{There are as many preference profiles at which $\Psi$ is unstable as preference profiles at which $\Phi$ is unstable.     

  }}\medskip

 \end{minipage}
 
 &

 \\ \hline \hline 
 
 \multicolumn{1}{c}{}
 
 \medskip
\end{tabular}
 \caption{Stability Comparison Criteria}\label{T1}
\end{table}
}}

We find an inverse relationship between instability and individual manipulability within the class of $\kappa$-stable mechanisms. Suppose that an increase in manipulability is defined as an expansion of the set of schools that students can attain by misreporting preferences. In classical school choice contexts, Chen et al. (2016) show that a stable mechanism $\Psi$ is more manipulable than other stable mechanisms $\Phi$ if and only if all students prefer $\Phi$ to $\Psi$.
Moreno-Garc\'ia and Torres-Mart\'inez (2026) extend this property to $\kappa$-stable mechanisms.  
Therefore, the inverse relationship between Pareto dominance and instability within the family of $\kappa$-stable mechanisms (see \autoref{TH0}) implies that more manipulability goes together with less instability. This result holds even when we measure manipulability using a weaker criterion that focuses on the {\emph{number}} of schools that students can attain by misreporting preferences (\autoref{TH2}).

{{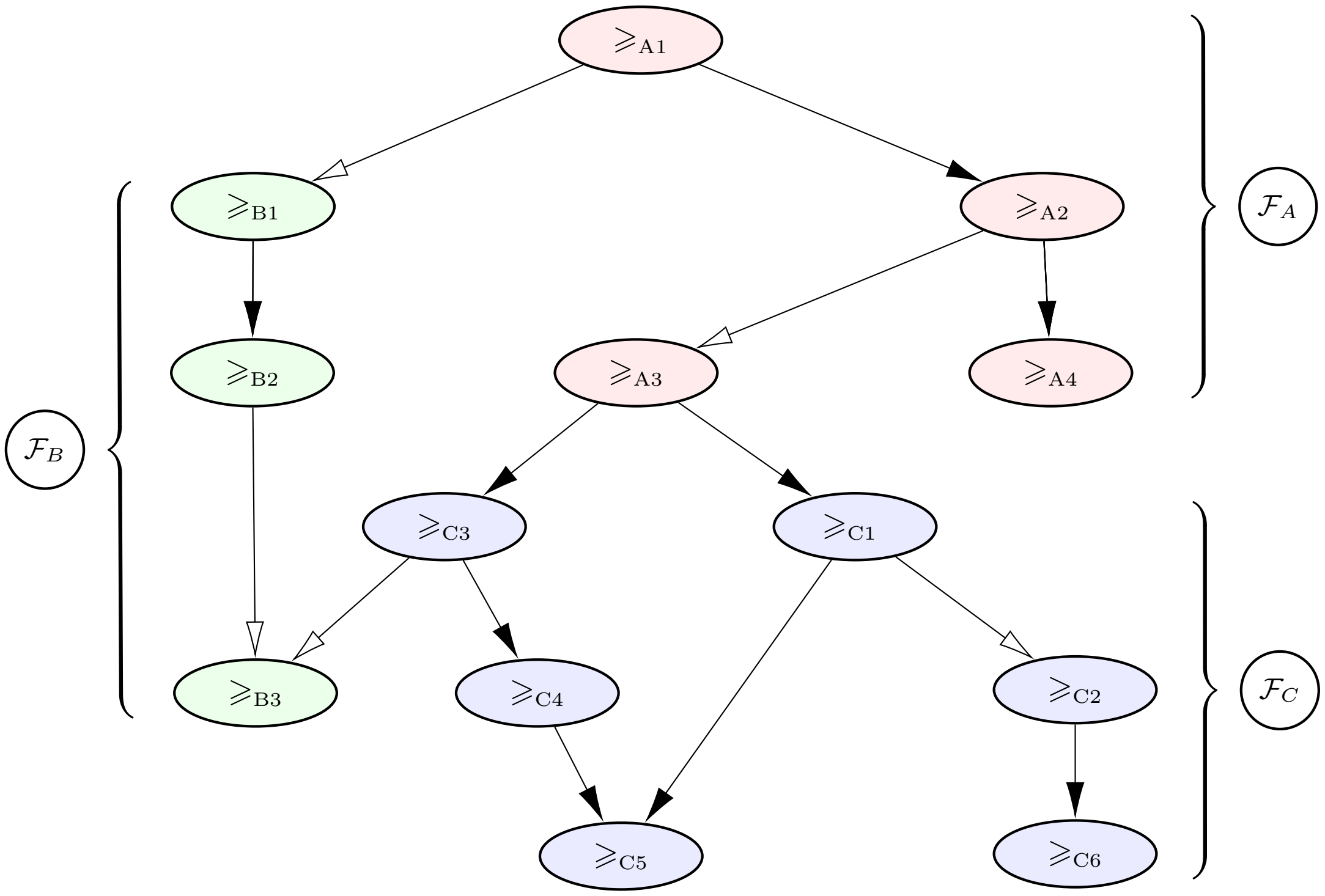
\begin{figure}[t!]
\vspace{0.9cm}
\begin{tikzpicture}[ar/.style={draw,-{Latex[open, length=4mm, width=2mm]}},
edge from parent/.style={draw,-{Latex[open,length=4mm, width=2mm]}},level distance=1.8cm,
  level 1/.style={sibling distance=6cm},
  level 2/.style={sibling distance=4cm},
level 3/.style={sibling distance=3cm},
        level 4/.style={sibling distance=2cm}]
  \usetikzlibrary{arrows}
\usetikzlibrary{shapes}
 \tikzstyle{every node}=[fill={rgb:blue,1.5;white,18}, thick, draw=black, ellipse, rounded corners, minimum width=50pt,
    align=center]
  \node (A1) [fill={rgb:red,1.5;white,18}, thick, draw=black, ellipse, rounded corners, minimum width=50pt,
    align=center]{$\geqslant_{\hbox{\tiny{A1}}}$}
    child {
    node (B1) [fill={rgb:green,1.5;white,18}, thick, draw=black, ellipse, rounded corners, minimum width=50pt,
    align=center,left=0.3cm]{
    $ \geqslant_{\hbox{\tiny{B1}}} $}
      child {node (B2) [fill={rgb:green,1.5;white,18}, thick, draw=black, ellipse, rounded corners, minimum width=50pt,
    align=center, right=1.1cm]  {$ \geqslant_{\hbox{\tiny{B2}}} $}}
      child {node (C3) [below left=1.4cm and -0.7cm] {$ \geqslant_{\hbox{\tiny{C3}}}$} edge from parent[draw=none]
      child {node (B3)  [fill={rgb:green,1.5;white,18}, thick, draw=black, ellipse, rounded corners, minimum width=50pt,
    align=center, left=1.15cm]  {$\geqslant_{\hbox{\tiny{B3}}}$}
      }     
      }
    }
    child { node (A2) [fill={rgb:red,1.5;white,18}, thick, draw=black, ellipse, rounded corners, minimum width=50pt,
    align=center, right=0.45cm] {$\geqslant_{\hbox{\tiny{A2}}}$}edge from parent[-{Latex[length=4mm, width=2mm]}]
    child { 
    node (A4) [fill={rgb:red,1.5;white,18}, thick, draw=black, ellipse, rounded corners, minimum width=50pt,
    align=center, right=-0.8cm] {$ \geqslant_{\hbox{\tiny{A4}}}$}
    node (A3)  [fill={rgb:red,1.5;white,18}, thick, draw=black, ellipse, rounded corners, minimum width=50pt,
    align=center, left=3.5cm] {$ \geqslant_{\hbox{\tiny{A3}}}$}
    child {node (C4) [below right =1.4cm and -0.2cm] {$ \geqslant_{\hbox{\tiny{C4}}}$} edge from parent[draw=none]}
    child {node (C1) [below left=-0.4cm and -1.5cm]  {$\geqslant_{\hbox{\tiny{C1}}}$ }edge from parent[-{Latex[length=4mm, width=2mm]}]
    child {node (C5) [below left=1.5cm and 0.9cm] {$\geqslant_{\hbox{\tiny{C5}}}$} edge from parent[-{Latex[length=4mm, width=2mm]}]}
    child {node (C2) [below right=-0.3cm and 0.75cm]  {$\geqslant_{\hbox{\tiny{C2}}}$}
    child {node (C6)  [below=-0.4cm] {$\geqslant_{\hbox{\tiny{C6}}} $}edge from parent[-{Latex[length=4mm, width=2mm]}]
    }   
    }   
    }}};
    \draw [
        decorate, 
        decoration={calligraphic brace, amplitude=7pt, mirror}, 
        very thick, pen colour={black}                  
    ] 
    ([xshift=-0.7cm]B1.north west) -- ([xshift=-0.7cm]B3.south west)
    node [fill={rgb:black,0.0;white,95}, 
    thick, draw=black, circle, minimum width=20pt,
    align=center, midway, left=0.5cm] {{\small{${\mathcal{F}}_B$}}};   
    \draw [
        decorate, 
        decoration={calligraphic brace, amplitude=7pt}, 
        very thick, pen colour={black}                  
    ] 
    ([xshift=5.33cm]A1.north east) -- ([xshift=0.9cm]A4.south east)
    node [fill={rgb:black,0.0;white,95}, 
    thick, draw=black, circle, minimum width=20pt,
    align=center, midway, right=0.5cm] {{\small{${\mathcal{F}}_A$}}};   
        \draw [
        decorate, 
        decoration={calligraphic brace, amplitude=7pt}, 
        very thick, pen colour={black}                  
    ] 
    ([xshift=3.03cm]C1.north east) -- ([xshift=0.65cm]C6.south east)
    node [fill={rgb:black,0.0;white,95}, 
    thick, draw=black, circle, minimum width=0pt,
    align=center, midway, right=0.5cm] {{\small{${\mathcal{F}}_C$}}};  
    \draw[-{Latex[length=4mm, width=2mm]}] (A2) -- (A4);
            \draw[-{Latex[length=4mm, width=2mm]}] (A3) -- (C3);
            \draw[-{Latex[length=4mm, width=2mm]}] (C3) -- (C4);
            \draw[-{Latex[length=4mm, width=2mm]}] (B1) -- (B2);
       \draw[-{Latex[length=4mm, width=2mm]}] (C4) -- (C5);
       \draw[ar] (A2) -- (A4);
        \draw[ar] (B2) -- (B3);
         \draw[ar] (A2) -- (A3);
\end{tikzpicture}
\medskip \medskip \medskip
    \caption{Relationships Among Comparisons}\label{F1}
    \footnotesize
\begin{minipage}{14cm}
\begin{spacing}{1} 
\begin{center}
\justifying
\vspace{0.3cm}
The relationships shown in this figure can be easily verified with the formal definitions provided in \autoref{S4}. The symbol $\geqslant_{\hbox{\tiny{u}}}\,$\tikz[baseline=-0.5ex] \draw[-{Latex[open, length=3mm, width=1.5mm]}] (0,0) -- (0.7,0);$\,\geqslant_{\hbox{\tiny{u}}'}$ indicates that the property $\Psi\geqslant_{\hbox{\tiny{u}}} \Phi\,\Rightarrow \, \Psi\geqslant_{\hbox{\tiny{u}}'} \Phi $ is satisfied, while $\geqslant_{\hbox{\tiny{u}}}\,$\tikz[baseline=-0.5ex]\draw[-{Latex[length=3mm,width=1.5mm]}] (0,0) -- (0.7,0);$\,\geqslant_{\hbox{\tiny{u}}'}$ indicates that both $\Psi\geqslant_{\hbox{\tiny{u}}} \Phi\,\Rightarrow \, \Psi\geqslant_{\hbox{\tiny{u}}'} \Phi $ and $\Psi>_{\hbox{\tiny{u}}} \Phi\,\Rightarrow \, \Psi>_{\hbox{\tiny{u}}'} \Phi $ hold. 
\end{center}
\end{spacing}
\end{minipage}
\end{figure}}}

We also study the relationship between students who can block a $\kappa$-stable mechanism and {\emph{unassigned}} students who can manipulate it (\autoref{PR5}). We show that each school that an unassigned student can get by manipulating a $\kappa$-stable mechanism is also a school with which she can form a blocking pair. In particular, every unassigned manipulating student is a blocking student. Interestingly, at each preference profile, the blocking students of ${\rm{DA}}^{\rm{S},\kappa}$ coincide with the manipulating students of ${\rm{DA}}^\kappa$. To show this property, we use the non-bossiness of the school-optimal stable mechanism (Afacan and Dur (2017)) and two properties of individual manipulability: only unassigned students can manipulate ${\rm{DA}}^\kappa$ (Pathak and S\"onmez (2013)), and the unassigned students who manipulate a $\kappa$-stable mechanism coincide with the students who manipulate ${\rm{DA}}^\kappa$ (Sirguiado (2024)). Furthermore, when school priorities satisfy Ergin's (2002) acyclicity condition, the following sets coincide at each preference profile: the blocking students of a $\kappa$-stable mechanism, the unassigned students who manipulate a $\kappa$-stable mechanism, and the students who manipulate  ${\rm{DA}}^\kappa$ (\autoref{C1}).

Although ${\rm{DA}}^{\kappa}$ is at least as unstable as ${\rm{DA}}^{\rm{S},\kappa}$ in every school choice context and under all comparison criteria, it is natural to ask whether it is possible to distinguish between two $\kappa$-stable mechanisms in terms of their instability. We show that the heterogeneity of school priorities is crucial to ensure this property: when school priorities are Ergin-acyclic, the 13 comparison criteria are uninformative, in the sense that every $\kappa$-stable mechanism is as unstable as any other. Furthermore, regardless of school priority orders, the criteria in ${\mathcal{F}}_B$ are always uninformative (\autoref{PR6}). However, the family ${\mathcal{F}}_B$  will prove useful for analyzing the effects that an increase in preference truncation has on instability, as well as for comparing $\kappa$-stable mechanisms with the immediate acceptance mechanism---also known as the Boston mechanism---and its truncated variants. 

We analyze what happens when the cap on the
number of schools that students can rank gets tighter. That is, assuming that $\kappa>\rho$, we compare $\kappa$-stable mechanisms with $\rho$-stable mechanisms from the perspective of their instability. For the comparison criteria in ${\mathcal{F}}_B$, we show that a tighter limit on list length never makes a truncated stable mechanism less unstable. Moreover, when top-priority students at different schools are sufficiently heterogeneous, every $\rho$-stable mechanism is more unstable than every $\kappa$-stable mechanism (\autoref{PR7}). Similar properties hold for $\geqslant_{\hbox{\tiny{C1}}}$, $\geqslant_{\hbox{\tiny{C2}}}$, $\geqslant_{\hbox{\tiny{C5}}}$, and  $\geqslant_{\hbox{\tiny{C6}}}$: every $\rho$-stable mechanism is at least as unstable as ${\rm{DA}}^{\rm{S},\kappa}$, and there are school priority orders under which every $\rho$-stable mechanism is more unstable than ${\rm{DA}}^{\rm{S},\kappa}$ (\autoref{PR7.2}). As a consequence, in markets with more students than available seats, every $\kappa$-stable mechanism is fairer than every $\rho$-stable mechanism under the comparison criteria in ${\mathcal{F}}_B$, while ${\rm{DA}}^{\rm{S},\kappa}$ is fairer than every $\rho$-stable mechanism under $\geqslant_{\hbox{\tiny{C1}}}$, $\geqslant_{\hbox{\tiny{C2}}}$, $\geqslant_{\hbox{\tiny{C5}}}$, and  $\geqslant_{\hbox{\tiny{C6}}}$ (\autoref{TH3}(i)-(ii)). 
Furthermore, as ${\rm{DA}}^\kappa$ is at least as unstable as any other $\kappa$-stable mechanism (see \autoref{TH0}), Bonkoungou and Nesterov (2025, Theorem 1) and the relationships between the criteria in ${\mathcal{F}}_C$ guarantee that every $\kappa$-stable mechanism is fairer than ${\rm{DA}}^\rho$ under  $\geqslant_{\hbox{\tiny{C1}}}$, $\geqslant_{\hbox{\tiny{C2}}}$, $\geqslant_{\hbox{\tiny{C5}}}$, and  $\geqslant_{\hbox{\tiny{C6}}}$ (\autoref{TH3}(iii)).
We also show that there are contexts in which $\kappa$-stable and $\rho$-stable mechanisms cannot be compared under the criteria in ${\mathcal{F}}_A$ (\autoref{EX2}). 

\begin{figure}[t!]
\vspace{0.3cm}
\begin{tikzpicture}[
    node distance=3cm,
    every node/.style={font=\large}
]
\node (A) at (0,0) {$\,\,{\rm{DA}}^{{\rm{S}},\kappa}\,$};
\node[draw, rectangle, rounded corners=4pt, thick,  fit=(A), inner sep=0.2pt] {};
\node (B) at (8,0) {$\,\,{\rm{DA}}^{\kappa}\,\,\,$};
\node[draw, rectangle, rounded corners=4pt, thick,  fit=(B), inner sep=0.2pt] {};
\node (B2) at (7.3,0) {};
    \draw[-{Latex[length=4mm, width=2mm]}, thick] (A) -- 
        node[midway, draw, ellipse, fill=white, 
             inner sep=2pt] {{\tiny{${\mathcal{F}}_A\cup {\mathcal{F}}_C$}}} (B2);
\begin{scope}[on background layer]          \node[fill={rgb:green,1.5;white,18}, draw, rectangle, thick, rounded corners=15pt, fit=(A)(B), inner sep=12pt] {};
\end{scope}
\filldraw[fill=white, draw=black, thick]
    (0.74,0.08) arc[start angle=90, end angle=-90, radius=0.075cm] -- cycle;

\node (C) at (0,-5) {$\,\,\,{\rm{DA}}^{{\rm{S}},\rho}\,$};
\node[draw, rectangle, rounded corners=4pt,  thick, fit=(C), inner sep=0.2pt] {};
\node (D) at (8,-5) {$\,{\rm{DA}}^{\rho}\,\,$};
\node (D3) at (7.3,-5) {};
\node[draw, rectangle, rounded corners=4pt, thick,  fit=(D), inner sep=0.2pt] {};
\draw[-{Latex[length=4mm, width=2mm]}, thick] (C) -- node[midway, draw, ellipse, fill=white, inner sep=2pt] {{\tiny{${\mathcal{F}}_A\cup {\mathcal{F}}_C$}}} (D3);
\begin{scope}[on background layer]             \node[fill={rgb:blue,1.5;white,18}, draw, rectangle, thick, rounded corners=15pt,  fit=(C)(D), inner sep=15pt] {};
\end{scope}
\filldraw[fill=white, draw=black, thick]
    (0.765,-4.92) arc[start angle=90, end angle=-90, radius=0.075cm] -- cycle;

\node (AA) at (-2,0) {{\huge{${\mathscr{S}}^{\kappa}$}}};
\node (BB) at (-2,-5) {{\huge{${\mathscr{S}}^\rho$}}};

\node (U) at (4,-0.59) {};
\node (W) at (4,-4.1) {};
\node (U2) at (4,-5.7) {};
\node (W2) at (4,-9.6) {};
\node (Z) at (7.9,-4.8) {};
\node (Z2) at (0,-4.1) {};
\node (UU) at (4,-0.6) {};
\node (UU1) at (7.9,-0.59) {};
\node (UU2) at (0,-0.186) {};
\node (WB1) at (1,-9.1) {};
\node (WB2) at (7,-9.1) {};
\node (U21) at (1,-5.69) {};
\node (U22) at (7,-5.69) {};
\node (U7) at (4,-5.69) {};
\node (W7) at (4,-9.1) {};

\node (F) at (1,-9.5) {$\,{\rm{IA}}^\sigma \,$};
\begin{scope}[on background layer]   
\node[fill={rgb:red,1.5;white,18}, draw, thick, rectangle, rounded corners=10pt,  fit=(F), inner sep=4pt] {};
\end{scope}

\node (F) at (4,-9.5) {$\,{\rm{IA}} \,$};
\begin{scope}[on background layer]   
\node[fill={rgb:red,1.5;white,18}, draw, thick, rectangle, rounded corners=10pt,  fit=(F), inner sep=4pt] {};
\end{scope}

\node (F) at (7,-9.5) {$\,{\rm{IA}}^\sigma \,$};
\begin{scope}[on background layer]   
\node[fill={rgb:red,1.5;white,18}, draw, thick, rectangle, rounded corners=10pt,  fit=(F), inner sep=4pt] {};
\end{scope}

\draw[thick] (9.08,0) to[bend left=80] 
        node[midway, fill={rgb:yellow,1.5;white,5}, draw, rectangle, rounded corners=6pt, 
             inner sep=4pt]{{\small{$\kappa> \rho$}}} 
(9.10,-4.9);

\draw[thick] (9.10,-5.1) to[bend left=60] 
        node[midway, fill={rgb:yellow,1.5;white,5}, draw, rectangle, rounded corners=6pt, 
             inner sep=4pt]{{\small{$\rho\geq \sigma$}}} 
(7.65,-9.5);

\draw[-{Latex[length=4mm, width=2mm]}, thick] (U) -- 
        node[pos=21/40, draw, ellipse, fill=white, 
             inner sep=1.8pt] {{\footnotesize{${\mathcal{F}}_B$}}} (W);
             \filldraw[fill=white, draw=black, thick]
    (4.08,-0.73) arc[start angle=0, end angle=-180, radius=0.08cm] -- cycle;

\draw[-{Latex[length=4mm, width=2mm]}, thick]
        (UU1) --
        node[pos=10/20, draw, ellipse, fill=white,
             inner sep=1.8pt] {{\tiny{$\begin{array}{ll}\geqslant_{\hbox{\tiny{C1}}},\,\geqslant_{\hbox{\tiny{C2}}} \\ \geqslant_{\hbox{\tiny{C5}}},\,\geqslant_{\hbox{\tiny{C6}}}
             \end{array}$}}} (Z);
             \filldraw[fill=white, draw=black, thick]
    (7.98,-0.73) arc[start angle=0, end angle=-180, radius=0.08cm] -- cycle;

\draw[-{Latex[length=4mm, width=2mm]}, thick]
        (UU2) --
        node[pos=10/20, draw, ellipse, fill=white,
             inner sep=1.8pt] {{\tiny{$\begin{array}{ll}\geqslant_{\hbox{\tiny{C1}}},\,\geqslant_{\hbox{\tiny{C2}}} \\ \geqslant_{\hbox{\tiny{C5}}},\,\geqslant_{\hbox{\tiny{C6}}}
             \end{array}$}}} (Z2);
             \filldraw[fill=white, draw=black, thick]
    (0.08,-0.31) arc[start angle=0, end angle=-180, radius=0.08cm] -- cycle;

\draw[-{Latex[length=4mm, width=2mm]}, thick] (U21) --
        node[midway, draw, ellipse, fill=white, 
             inner sep=1.8pt] {\footnotesize{${\mathcal{F}}_B$}} (WB1);
             \filldraw[fill=white, draw=black, thick]
    (1.08,-5.83) arc[start angle=0, end angle=-180, radius=0.08cm] -- cycle;

\draw[-{Latex[length=4mm, width=2mm]}, thick] (U7) -- 
        node[midway, draw, ellipse, fill=white, 
             inner sep=1.8pt] {{\footnotesize{${\mathcal{F}}_B$}}} (W7);
             \filldraw[fill=white, draw=black, thick]
    (4.08,-5.83) arc[start angle=0, end angle=-180, radius=0.08cm] -- cycle;

\draw[-{Latex[length=4mm, width=2mm]}, thick] (U22) --
         node[pos=10/20, draw, ellipse, fill=white,
             inner sep=1.8pt] {{\footnotesize{$\geqslant_{\hbox{\tiny{C2}}},\,\geqslant_{\hbox{\tiny{C6}}}$}}} 
        (WB2);       
        \filldraw[fill=white, draw=black, thick]
    (7.08,-5.83) arc[start angle=0, end angle=-180, radius=0.08cm] -- cycle;
\end{tikzpicture}
\medskip \medskip
    \caption{Fairness in Constrained School Choice}\label{F2}
    \footnotesize
\begin{minipage}{13.6cm}
\begin{spacing}{1} 
\begin{center}
\justifying
\vspace{0.4cm}
A graphical summary of \autoref{TH1}, \autoref{TH3}, and \autoref{TH4}. Given a set $I$ of students and a set $S$ of schools with capacities $(q_s)_{s\in S}$, it is assumed that $\vert I\vert > \sum_{s\in S} q_s$, $\vert S\vert \geq 4$, and $\kappa,\rho,\sigma\in \{2,\ldots, \vert S\vert-1\}$. The symbols ${\mathscr{S}}^\kappa$ and ${\mathscr{S}}^\rho$ denote the families of $\kappa$-stable and $\rho$-stable mechanisms, respectively. We indicate by 
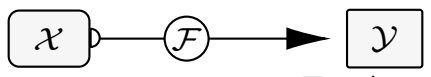
\begin{tikzpicture}[baseline=-0.5ex] 
\node (QQ) at (-0.27,0) {\tiny{$\,{\mathcal{X}}\,$}};
\begin{scope}[on background layer]   
\node[fill={rgb:black,1.5;white,40}, draw, rectangle, rounded corners=2pt,  fit=(QQ), inner sep=0.2pt] {};
\end{scope}
\node (QQ2) at (1.95,0) {\tiny{$\,{\mathcal{Y}}\,$}};
\begin{scope}[on background layer]   
\node[fill={rgb:black,1.5;white,40}, draw, rectangle, rounded corners=0.5pt,  fit=(QQ2), inner sep=0.05pt] {};
\end{scope}
\draw[-{Latex[length=3mm, width=1.5mm]}] (0,0) --  node[pos=2/5, draw, circle, fill=white, inner sep=0.4pt] {{\tiny{$\mathcal{F}$}}} (1.6,0);
\filldraw[fill=white, draw=black]
    (0.005,0.065) arc[start angle=90, end angle=-90, radius=0.06cm] -- cycle;\end{tikzpicture} \hspace{0.005cm} that every mechanism in ${\mathcal{X}}$ is fairer than every mechanism in ${\mathcal{Y}}$ under the comparison criteria in ${\mathcal{F}}$. Assuming that $\kappa>\rho$, the seminal work of Bonkoungou and Nesterov (2025) shows that the following properties hold:
\end{center}
\end{spacing}
\vspace{0.3cm}
\hspace{0.8cm}\begin{tikzpicture}
    [node distance=3cm,
    every node/.style={font=\large}]
\node (A) at (2,0) {$\,{\rm{DA}}^{\kappa}\,$};
\begin{scope}[on background layer]   
\node[fill={rgb:green,1.5;white,18}, draw, thick, rectangle, rounded corners=5pt,  fit=(A), inner sep=0.7pt] {};
\end{scope}
\node (B) at (8.2,0) {$\,{\rm{DA}}^{\rho}\,$};
\begin{scope}[on background layer]   
\node[fill={rgb:blue,1.5;white,18}, draw, thick, rectangle, rounded corners=5pt,  fit=(B), inner sep=0.7pt] {};
\end{scope}
\node (C) at (13,0) {$\,{\rm{IA}}^{\rho}\,$};
\begin{scope}[on background layer]   
\node[fill={rgb:red,1.5;white,18}, draw, thick, rectangle, rounded corners=5pt,  fit=(C), inner sep=2pt] {};
\end{scope}
\node (B1) at (7.4,0) {};
\node (C1) at (12.4,0) {};
    \draw[-{Latex[length=4mm, width=2mm]}, thick] (2.6,0) -- node[pos=9/20, draw, ellipse, fill=white, 
             inner sep=1.2pt] {{\tiny{$\begin{array}{ll}\geqslant_{\hbox{\tiny{C1}}},\,\geqslant_{\hbox{\tiny{C2}}}\end{array}$}}} (B1);
             \filldraw[fill=white, draw=black, thick]
    (2.58,0.068) arc[start angle=90, end angle=-90, radius=0.075cm] -- cycle;
\draw[-{Latex[length=4mm, width=2mm]}, thick] (8.8,0) -- node[midway, draw, ellipse, fill=white, 
             inner sep=1.2pt] {{\tiny{$\geqslant_{\hbox{\tiny{C2}}}$}}} (C1);
             \filldraw[fill=white, draw=black, thick]
    (8.77,0.068) arc[start angle=90, end angle=-90, radius=0.075cm] -- cycle;
\end{tikzpicture}
\vspace{0.15cm}
\end{minipage}
\end{figure}
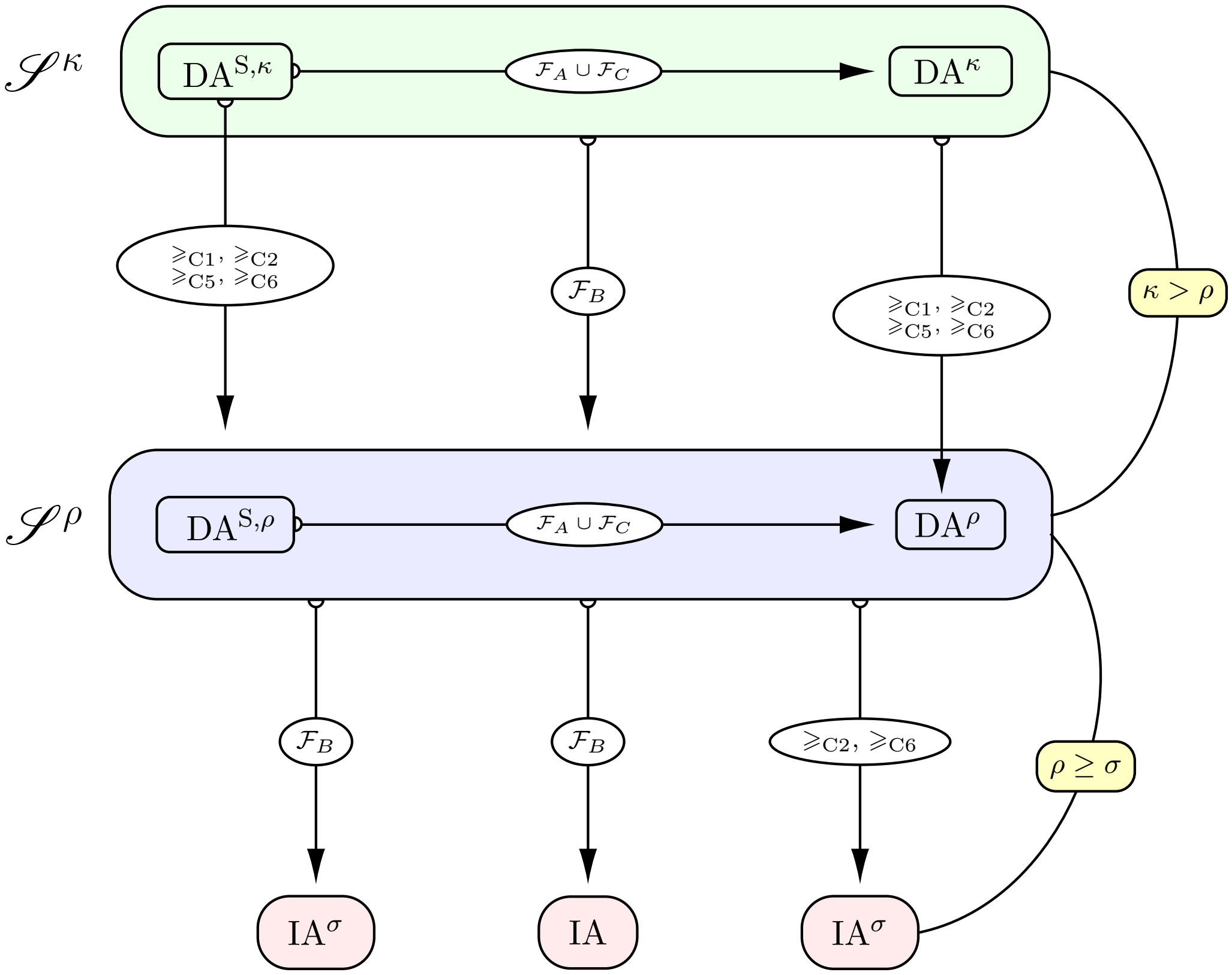

We conclude by comparing $\kappa$-stable mechanisms with the immediate acceptance mechanism and its truncated variants. Assuming that $\kappa\geq\rho>1$, \autoref{TH0} and \autoref{TH3} jointly with Bonkoungou and Nesterov (2025, Theorem 2) allow us to show that every $\kappa$-stable mechanism is fairer than the $\rho$-truncated immediate acceptance mechanism, denoted by ${\rm{IA}}^\rho$, under the comparison criteria $\geqslant_{\hbox{\tiny{\rm{C2}}}}$ and $\geqslant_{\hbox{\tiny{\rm{C6}}}}$. Furthermore, we can obtain a much broader comparison under each criteria in  ${\mathcal{F}}_B$: given  $\kappa>1$ and $\rho\geq 1$, every $\kappa$-stable mechanism is fairer than ${\rm{IA}}^\rho$ (see \autoref{PR8} and \autoref{TH4}). 
However, the criteria in ${\mathcal{F}}_A$ cannot be used to compare $\kappa$-stable mechanisms with truncated immediate acceptance mechanisms (\autoref{EX3} and \autoref{EX4}). 
These results highlight the value of the criteria in ${\mathcal{F}}_B\cup {\mathcal{F}}_C$ for evaluating some real-world reforms to school admission systems. Our main results on fairness in constrained school choice are summarized in \autoref{F2}. Moreover, \autoref{F3} illustrates the relationships between blocking and manipulating students.

The remainder of the paper is organized as follows. Section 2 links our results to the related literature. Section 3 introduces the classical and constrained school choice contexts, while Section 4 gives a detailed description of the criteria used to compare instability. Section 5 analyzes instability within the class of $\kappa$-stable mechanisms. Section 6 explores the inverse relationship between instability and individual manipulability. Section 7 examines the informativeness of the comparison criteria. Section 8 evaluates the impact on stability of tightening preference truncations, while Section 9 compares $\kappa$-stable mechanisms with immediate acceptance mechanisms and its truncated variants. Finally, Section 10 provides some remarks on topics for future research.

\section{Related literature}\label{S2}

We contribute to a growing literature on school choice that compares mechanisms when properties such as stability, Pareto efficiency, or strategy-proofness are compromised by institutional designs (see Pathak and Sönmez (2013), Chen and Kesten (2017),  Abdulkadiro\u{g}lu et al. (2020), Bonkoungou and Nesterov (2021, 2023, 2025), Decerf and Van der Linden (2021), Doğan and Ehlers (2021, 2022), Tang and Zhang (2021), Imamura and Tomoeda (2022), Nesterov et al. (2024), Lomakin et al. (2024), Afacan et al. (2026), Kwon and Shorrer (2026), and Moreno-García and Torres-Martínez (2026)). Although most of these articles focus on incentives to misreport preferences rather than on instability, they are methodologically close to our work, as many of the criteria in ${\mathcal{F}}_A\cup {\mathcal{F}}_B\cup {\mathcal{F}}_C$ are analogous to those previously applied to study individual or coalitional manipulability. 

Bonkoungou and Nesterov (2025) study whether a series of reforms to school admissions processes around the world have improved fairness. They show that relaxing the list-length cap under the student-optimal stable mechanism reduces instability according to $\geqslant_{\hbox{\tiny{C1}}}$ and $\geqslant_{\hbox{\tiny{C2}}}$. Moreover, they find that ${\rm{DA}}^\kappa$ is fairer than ${\rm{IA}}^\kappa$ under $\geqslant_{\hbox{\tiny{C2}}}$, although these mechanisms are not comparable under $\geqslant_{\hbox{\tiny{C1}}}$ when there are several students and schools. Furthermore, they also demonstrate that each manipulating student of ${\rm{DA}}^\kappa$ can block the outcome of this mechanism, and that the reciprocal property holds when all schools have the same priority order. Our analysis extends these results in several directions. We characterize instability in the entire class of $\kappa$-stable mechanisms, showing that ${\rm{DA}}^{\rm{S},\kappa}$ minimizes instability under our 13 comparison criteria, while ${\rm{DA}}^\kappa$ maximizes it. Moreover, when there are more students than available seats, we show that ${\rm{DA}}^{\rm{S},\kappa}$ is fairer than ${\rm{DA}}^\kappa$ under all criteria in ${\mathcal{F}}_A\cup {\mathcal{F}}_C$, and that every $\kappa$-truncated stable mechanism is fairer than every $\rho$-stable mechanism under many criteria in ${\mathcal{F}}_B\cup {\mathcal{F}}_C$ whenever $\kappa>\rho\geq 1$. Given $\kappa>1$ and $\rho>1$, we demonstrate that every $\kappa$-truncated stable mechanism is fairer than every $\rho$-truncated immediate acceptance mechanism under the criteria in ${\mathcal{F}}_B$. We also characterize the relationship between blocking and manipulating students within the class of $\kappa$-stable mechanisms. 

Our paper is also related to recent work on the relationship between manipulability and welfare. Chen et al. (2016) show that lower individual manipulability---measured as a contraction in the set of schools that can be attained through misreporting preferences---is equivalent to Pareto dominance within the set of stable mechanisms. Moreno-García and Torres-Martínez (2026) extend this equivalence to coalitional manipulability and to truncated stable mechanisms. In particular, within the class of $\kappa$-stable mechanisms, they show that ${\rm{DA}}^\kappa$ and ${\rm{DA}}^{\rm{S},\kappa}$ minimize and maximize individual/coalitional manipulability, respectively. We show that this ranking is reversed when instability is considered, because improvements in efficiency never shrink the set of blocking pairs. Hence, the least manipulable $\kappa$-stable mechanism maximizes instability, and the most manipulable $\kappa$-stable mechanism minimizes it. 

Haeringer and Klijn (2009) study preference-revelation games in which students can only report truncated preferences. They show that, independently of the maximal number $\kappa\geq 1$ of admissible schools that can be reported, the Nash equilibria of the game induced by ${\rm{IA}}^\kappa$ coincide with the stable matchings of the underlying classical school choice problem (cf., Ergin and Sönmez (2006)). Moreover, this property holds for ${\rm{DA}}^\kappa$ if and only if school priorities are Ergin-acyclic. Gimbert et al. (2026) extend the analysis to a model with incomplete information. In our work, we focus on the outcomes of $\kappa$-stable mechanisms under true preferences, rather than equilibrium outcomes under strategic preference revelation. Interestingly,  the existence of Ergin cycles in school priority orders (the condition that prevents the Nash implementability of stable matchings through the game induced by ${\rm{DA}}^\kappa$) is necessary and sufficient to guarantee that there are criteria in ${\mathcal{F}}_A\cup {\mathcal{F}}_B\cup {\mathcal{F}}_C$ capable of distinguishing between $\kappa$-stable mechanisms. 

Abdulkadiro\u{g}lu et al. (2020), Doğan and Ehlers (2021, 2022), Tang and Zhang (2021), Afacan et al. (2026), and  Kwon and Shorrer (2026) also compare mechanisms in terms of their stability. In one-to-one markets, Abdulkadiro\u{g}lu et al. (2020) show that the top-trading cycles mechanism (TTC) minimizes instability within the class of Pareto-efficient and strategy-proof mechanisms under the comparison criterion $\geqslant_{\hbox{\tiny{A1}}}$.\footnote{This mechanism was introduced by Abdulkadiro\u{g}lu and Sönmez (2003) and adapts Gale's top trading cycles mechanism (Shapley and Scarf, 1974) to school choice contexts.} Moreover, for many-to-one matching markets, they show that TTC admits less justified envy than serial dictatorship in an average sense. In classical school choice contexts, Doğan and Ehlers (2021) examine whether efficient mechanisms that implement Pareto improvements over the student-optimal stable mechanism---such as the efficiency-adjusted deferred acceptance mechanism (EADA) introduced by Kesten (2010)---can be minimally unstable under comparison criteria such as $\geqslant_{\hbox{\tiny{A1}}}$, $\geqslant_{\hbox{\tiny{A3}}}$, $\geqslant_{\hbox{\tiny{A4}}}$, and $\geqslant_{\hbox{\tiny{C1}}}$. Tang and Zhang (2021) show that the outcome of EADA is {\emph{weakly stable}} (none of its blocking pairs can be matched in an assignment with a weakly smaller set of blocking
pairs) and {\emph{self-constrained efficient}} (it is not Pareto dominated by another matching with a weakly smaller set of blocking
pairs). Focusing on the class of Pareto-efficient and strategy-proof mechanisms---and assuming that all schools have capacity one---Doğan and Ehlers (2022) show that TTC minimizes instability under $\geqslant_{\hbox{\tiny{A1}}}$, $\geqslant_{\hbox{\tiny{A3}}}$, $\geqslant_{\hbox{\tiny{A4}}}$, and $\geqslant_{\hbox{\tiny{C1}}}$. Moreover, they characterize the school priority orders for which these results remain valid in many-to-one markets. Afacan et al. (2026) show that EADA minimizes instability under $\geqslant_{\hbox{\tiny{A3}}}$ in a broad class of Pareto efficient mechanisms, while Kwon and Shorrer (2026) show that EADA minimizes instability under $\geqslant_{\hbox{\tiny{A1}}}$ in the set of Pareto efficient and individually rational mechanisms. These papers are only marginally related to our work, because they focus on classical school choice problems and on departures from stability that either ensure efficiency or Pareto dominates the outcome of DA, whereas we consider departures from stability in constrained school choice.

\newpage

\section{Model}\label{S3}
In a {\bf{school choice context}} $(I, S, \succ, q)$, there is a finite set $I = \{1, \dots, n\}$ of students and a finite set $S$ of schools, with $\vert S\vert \geq 2$. Each school $s \in S$ has a quota $q_s \ge 1$ and ranks students according to a strict priority order $\succ_s$. We denote the capacity vector by $q = (q_s)_{s \in S}$ and the profile of school priorities by $\succ \; = (\succ_s)_{s \in S}$.

Every student $i$ has a complete, transitive, and strict preference $P_i$ defined on $S\cup \{s_0\}$, where $s_0$ denotes an outside option. Hence, a school $s$ is acceptable for $i$ whenever $s P_{i} s_0.$ We denote by $R_{i}$ the weak preference associated with $P_{i}$ (i.e., $sR_i s'$ if and only if $s P_i s'$ or $s=s'$). Let ${\mathcal P}$ be the set of strict linear orders defined on $S \cup \{ s_0 \}$ and $P = (P_{i})_{i \in I}\in {\mathcal{P}}^n$ the profile of students' preferences.  The tuple $(I, S, \succ, q, P)$ specifies a {\bf school choice problem}. 

A {\bf matching} is a function $\mu:I \rightarrow S \cup \{ s_0 \}$ that determines an assignment $\mu(i)$ for each student $i$, and satisfies $|\mu^{-1}(s)| \leq q_{s}$ for all $s\in S$, where $\mu^{-1}(s) := \{ i \in I : \mu(i)= s\}.$ A matching $\mu$ is {\bf{individually rational}} at $P$ when $\mu(i) R_{i}  s_0$ for every $i \in I$, while it is {\bf{Pareto efficient}} when for every matching $\eta\neq \mu$ there exists $i\in I$ such that $\mu(i) P_i \eta(i)$. We refer to $(i,s)\in I\times S$ as a {\bf{blocking pair}} for $\mu$ at $P$ when $s P_i \mu(i)$ and either $\vert \mu^{-1} (s)\vert  < q_s$ or $i \succ_{s} j$ for some $j\in \mu^{-1}(s)$. 
A student $i$ can block $\mu$ at $P$ when there exists $s\in S$ such that $(i,s)$ is a blocking pair for $\mu$ at $P$. A matching $\mu$ is {\bf{stable}} at $P$ when it is individually rational at $P$ and no student can block it at $P$. 

The student-proposing Deferred Acceptance algorithm, introduced by Gale and Shapley (1962), always generates a stable matching for any given problem $(I, S, \succ, q, P)$ and operates as follows:
\begin{itemize}
    \item \emph{Step 1.} Each student $i$ applies to her most preferred acceptable school according to $P_i$, if any. Each school $s \in S$ tentatively accepts its highest-priority applicants according to $\succ_s$, up to its capacity $q_s$, and rejects all other applicants.

    \item \emph{Step $r > 1$.} Each student who was rejected in Step $r-1$ applies to her preferred acceptable school among those that have not yet rejected her, if any. Each school $s \in S$ pools its new applicants together with those tentatively held from Step $r-1$, and tentatively holds the highest-priority students up to capacity $q_s$, and rejects the rest.

    \item \emph{End.} The algorithm terminates when no student is rejected or no application is made. Each school is then definitively assigned the students it tentatively holds, and students who exhausted all acceptable schools are matched to $s_0$ (i.e., they remain unassigned).
\end{itemize}

Given $(I,S,\succ,q)$, the outcome of this algorithm is denoted by ${\rm{DA}}(P)$. Gale and Shapley (1962) show that ${\rm{DA}}(P)$ is the {\bf{student-optimal stable matching}} of $(I, S, \succ, q, P)$, in the sense that ${\rm{DA}}_i(P)R_i \mu(i)$ for all $i\in I$ and for every stable matching $\mu$ of $(I, S, \succ, q, P)$. Symmetrically, the school-proposing Deferred Acceptance algorithm, in which schools make proposals and students hold their preferred acceptable offers up to unit capacity, produces the {\bf{school-optimal stable matching}}, denoted by ${\rm{DA}}^{\rm{S}}(P)$.

Let ${\mathcal M}$ be the set of matchings. A {\bf mechanism} is a function $\Phi:  {\mathcal P}^n\rightarrow {\mathcal M}$ that associates a matching with each preference profile. We denote by $\Phi_i(P)$ the assignment of student $i$ when preferences are $P$. Analogously, $\Phi_s(P)$ are the students assigned to $s\in S\cup \{s_0\}$ under $P$. A mechanism $\Phi$ is {\bf{stable}} when $\Phi(P)$ is stable in $(I,S,\succ, q, P)$ for all $P\in {\mathcal{P}}^n$.

Given $\Psi, \Phi:{\mathcal{P}}^n\rightarrow {\mathcal{M}}$, we say that $\Psi$ {\bf{Pareto dominates}} $\Phi$ when for all $i\in I$ and $P\in {\mathcal{P}}^n$ we have $\Psi_i(P) R_i \Phi_i(P)$, and there exist $j\in I$ and $\widetilde{P}\in {\mathcal{P}}^n$ such that $\Psi_j(\widetilde{P}) \widetilde{P}_j \Phi_j(\widetilde{P})$. 

In a constrained school choice market, there is a limit on the number of schools that students can include in their reported preferences. For every $P=(P_i)_{i\in I}\in {\mathcal{P}}^n$ and $\kappa\geq 1$, let $P^\kappa_i $ be the preference relation that respects the order of schools induced by $P_i$ but considers $s\in S$ acceptable only when $sP_ i s_0$ and $\vert \{s'\in S: s'R_i s\}\vert \leq \kappa$. Notice that, since $P^\kappa_i$ is obtained from $P_i$ by repositioning the outside option $s_0$, for all $s,s'\in S,$ we have $sP^\kappa_i s'$ if and only if $s P_i s'$. Let  $P^\kappa=(P^\kappa_i)_{i\in I}$. 

A mechanism $\Phi:  {\mathcal P}^n\rightarrow {\mathcal M}$ is {\bf ${\bm{\kappa}}$-stable} when $\Phi(P)$ is a stable matching  of $(I,S,\succ, q, P^\kappa)$ for all $P\in {\mathcal{P}}^n$. Within the class of $\kappa$-stable mechanisms defined on $\mathcal{P}^n$, denoted by ${\mathscr{S}}^\kappa$, the following mechanisms play a central role:
\begin{itemize}
    \item The {\bf{student-optimal $\boldsymbol{\kappa}$-stable mechanism}}, ${\rm{DA}}^\kappa: \mathcal{P}^n \rightarrow \mathcal{M}$, which associates with each $P\in {\mathcal{P}}^n$ the matching obtained by implementing the student-proposing Deferred Acceptance algorithm on the truncated problem $(I, S, \succ, q, P^\kappa)$. That is, ${\rm{DA}}^\kappa(P) := {\rm{DA}}(P^\kappa)$.
    \item The {\bf{school-optimal $\boldsymbol{\kappa}$-stable mechanism}}, ${\rm{DA}}^{{\rm{S}},\kappa}: \mathcal{P}^n \rightarrow \mathcal{M}$, which associates with each preference profile $P$ the outcome of the school-proposing Deferred Acceptance algorithm on $(I, S, \succ, q, P^\kappa)$. That is, ${\rm{DA}}^{{\rm{S}},\kappa}(P) := {\rm{DA}}^{\rm{S}}(P^\kappa)$.
\end{itemize}

When $\kappa \ge |S|$, these mechanisms coincide with the standard student-optimal stable mechanism ${\rm{DA}}$ and school-optimal stable mechanism ${\rm{DA}}^{\rm{S}}$, respectively.\\

\section{Measures of instability}\label{S4}

Given a mechanism $\Phi:{\mathcal{P}}^n\rightarrow {\mathcal{M}}$ and $P\in {\mathcal{P}}^n$, a school $s\in S$ is attainable through blocking for student $i$ under $\Phi$ at $P$ when $(i,s)$ is a blocking pair for $\Phi(P)$ at $P$. Let $\widehat{\mathcal A}_{\Phi}(i,P)$ be the schools that are attainable through blocking for $i$ under $\Phi$ at  $P$ and consider the sets defined by 
$$\widehat{\mathcal A}^+_{\Phi}(i, P_i):=\bigcup_{P'\in {\mathcal{P}}^n: P'_i=P_i} \widehat{\mathcal A}_{\Phi}(i, P'), \quad\quad\quad\,\,\, \widehat{\mathcal A}^{+}_{\Phi}(i):=\bigcup_{P\in {\mathcal{P}}^n}\widehat{\mathcal A}_{\Phi}(i, P).$$

Hence, $\widehat{\mathcal A}^+_{\Phi}(i, P_i)$ is the family of schools that are attainable through blocking for $i$ under $\Phi$ at preference profiles of the form $(P_i,P'_{-i})$, while $\widehat{\mathcal A}^{+}_{\Phi}(i)$ is the collection of schools that are attainable through blocking for $i$ under $\Phi$ at the different preference profiles. 

Let $I_{\Phi}(P)$ be the students who can block $\Phi(P)$ at $P$. Hence, $i\in I_{\Phi}(P)$ if and only if $\widehat{\mathcal A}_{\Phi}(i,P)$ is a non-empty set.
For each $i\in I$ and $P_{i}\in {\mathcal{P}}$, denote by 
$\widehat{\mathcal{P}}_\Phi(i,P_{i})$ the collection of preference profiles at which $i$ can block $\Phi$ when her preferences are $P_{i}$. That is, $$\widehat{\mathcal{P}}_\Phi(i,P_{i}):=\{P'\in{\mathcal{P}}^n: i\in I_\Phi(P'),\,\, P'_i=P_i \, \}.$$ 
It follows that $ \widehat{\mathcal{P}}_\Phi(i,P_{i})\neq \emptyset$ if and only if $\widehat{\mathcal{A}}^+_\Phi(i,P_{i})\neq \emptyset$. 

\newpage

Consider the sets
$$\widehat{\mathcal{P}}^+_\Phi(i):=\bigcup_{P_i\in {\mathcal{P}}} \widehat{\mathcal{P}}_\Phi(i,P_{i}),\quad\quad\quad \quad \widehat{\mathcal{P}}^+_\Phi:=\bigcup_{i \in I} \widehat{\mathcal{P}}^+_\Phi(i).$$

The elements of $\widehat{\mathcal{P}}^+_\Phi(i)$ are the preference profiles at which $i$ can block $\Phi$, while $\widehat{\mathcal{P}}^+_\Phi$ are the preference profiles at which some students can block $\Phi$. Hence,  $\widehat{\mathcal{P}}^+_\Phi(i)\neq \emptyset$ if and only if $\widehat{\mathcal{A}}^+_\Phi(i)\neq \emptyset$, and $P\in \widehat{\mathcal{P}}^+_\Phi$ if and only if $I_\Phi(P)\neq \emptyset$.\\

We will formalize the definitions of the criteria for comparing instability described in \autoref{T1}. Recall that $\boldsymbol{\Psi \geqslant_{\hbox{\tiny{{\bf{u}}}}} \Phi}$ indicates that {\bf{${\boldsymbol{\Psi}}$ is at least as unstable as ${\boldsymbol{\Phi}}$ under $\boldsymbol{\geqslant_{\hbox{\tiny{u}}}}$}}, and $\boldsymbol{\Psi >_{\hbox{\tiny{\bf{u}}}}\Phi}$ indicates that $\boldsymbol{\Psi}$ {\bf{is more unstable than $\boldsymbol{\Phi}$ under $\boldsymbol{\geqslant_{\hbox{\tiny{u}}}}$}} (i.e., $\Psi \geqslant_{\hbox{\tiny{u}}} \Phi$ and $\Phi \ngeqslant_{\hbox{\tiny{u}}} \Psi$).  \\

First, we describe the family ${\mathcal{F}}_A$ of comparison criteria. Every criterion in this family compares mechanisms using information about the set of schools that students can attain through blocking at the different preference profiles. Hence, the criteria in ${\mathcal{F}}_A$ determine comparisons that continue to hold {\emph{ex-post}}, after preferences are reported. \\

\begin{table}[ht]
\noindent $\,\,$
\begin{tabular}{|lll|}
\hline  
{\bf Symbol}  \quad\quad  \quad\quad  & {\bf Meaning}   & \quad  \\  

\hline\hline

$\Psi \geqslant_{\hbox{\tiny{A1}}} \Phi $  & 
  
\begin{minipage}{11.3cm}
\medskip
\linespread{1}\selectfont

For each $P\in {\mathcal{P}}^n$ and $i\in I$,\,$\widehat{\mathcal A}_{\Phi}(i,P) \subseteq  \widehat{\mathcal A}_{\Psi}(i,P)$. \medskip
\end{minipage}

&
 
\\ \hline

 $\Psi \geqslant_{\hbox{\tiny{A2}}} \Phi $  &  
  
\begin{minipage}{11.3cm}
\medskip
  
\linespread{1}\selectfont
For each $P  \in {\mathcal{P}}^n$  and $i\in I$,\, $\vert \widehat{\mathcal A}_{\Phi}(i,P)\vert \leq  \vert \widehat{\mathcal A}_{\Psi}(i, P)\vert $.\medskip

 \end{minipage}

 &

  \\ \hline

   $\Psi \geqslant_{\hbox{\tiny{A3}}} \Phi $  &  
  
\begin{minipage}{11.3cm}
\medskip
  
\linespread{1}\selectfont
For each $P  \in {\mathcal{P}}^n$ and $i\in I$,\, $\widehat{\mathcal A}_{\Phi}(i,P)\neq \emptyset \Longrightarrow    \widehat{\mathcal A}_{\Psi}(i, P)\neq \emptyset $.

This property is equivalent to any of the following conditions:
\begin{itemize}
\item For all $P\in {\mathcal{P}}^n,\,   I_{\Phi}(P) \subseteq  I_{\Psi}(P).$
\item For each $i\in I$ and $P_i\in {\mathcal{P}}$, $\widehat{\mathcal{P}}_\Phi(i,P_{i})\subseteq \widehat{\mathcal{P}}_\Psi (i,P_i)$.
\item For each $i\in I$, $\widehat{\mathcal{P}}^+_\Phi(i)\subseteq \widehat{\mathcal{P}}^+_\Psi(i)$.\medskip\vspace{0.1cm}
\end{itemize}

 \end{minipage}

 &

  \\ \hline

   $\Psi \geqslant_{\hbox{\tiny{A4}}} \Phi $  &  
  
\begin{minipage}{11.3cm}
\medskip
  
\linespread{1}\selectfont
For each $P  \in {\mathcal{P}}^n$,\, $\sum_{i\in I} \vert \widehat{\mathcal A}_{\Phi}(i,P)\vert \leq \sum_{i\in I} \vert \widehat{\mathcal A}_{\Psi}(i, P)\vert$.\medskip

 \end{minipage}

 &

  \\ \hline \hline 

   \multicolumn{1}{c}{}
   
  \medskip
\end{tabular}
    \caption{The Family ${\mathcal{F}}_A$ of Criteria for Comparing Instability}\label{T2}
\end{table} 

The criteria in the following family, denoted by ${\mathcal{F}}_B$, compare mechanisms using information about the set of schools that students {\emph{could}} attain through blocking. More precisely, for each student and every preference relation that she might have, the comparison criteria in ${\mathcal{F}}_B$ take into account information about the schools that have a positive probability of being attained through blocking, when all preference profiles are equiprobable. Therefore, to some extent, these criteria are compatible with {\emph{ex-ante}} evaluations, because they determine 
relationships that may be consistent with the comparisons that a student---who only knows her own preferences---would make.

\begin{table}[ht]
\noindent $\,\,$
\begin{tabular}{|lll|}
\hline  
{\bf Symbol}  \quad\quad  \quad\quad  & {\bf Meaning}   & \quad  \\  

\hline\hline

$\Psi \geqslant_{\hbox{\tiny{B1}}} \Phi $  &  
  
\begin{minipage}{11.3cm}
\medskip
  
\linespread{1}\selectfont
For each $i\in I$ and $P_i  \in {\mathcal{P}}$,\, $\widehat{\mathcal A}^+_{\Phi}(i,P_i) \subseteq  \widehat{\mathcal A}^+_{\Psi}(i, P_i)$.\medskip

 \end{minipage}

 &

  \\ \hline

   $\Psi \geqslant_{\hbox{\tiny{B2}}} \Phi $  &  
  
\begin{minipage}{11.3cm}
\medskip
  
\linespread{1}\selectfont
For each $i\in I$ and $P_i  \in {\mathcal{P}}$,\, $\vert \widehat{\mathcal A}^+_{\Phi}(i,P_i)\vert \leq  \vert \widehat{\mathcal A}^+_{\Psi}(i, P_i)\vert $.\medskip

 \end{minipage}

 &

  \\ \hline

   $\Psi \geqslant_{\hbox{\tiny{B3}}} \Phi $  &  
  
\begin{minipage}{11.3cm}
\medskip
  
\linespread{1}\selectfont
For each $i\in I$ and $P_i  \in {\mathcal{P}}$,\, $\widehat{\mathcal A}^+_{\Phi}(i,P_i)\neq \emptyset \Longrightarrow    \widehat{\mathcal A}^+_{\Psi}(i, P_i)\neq \emptyset $.

Equivalently, for each $i\in I$ and $P_i\in {\mathcal{P}}$, $\widehat{\mathcal P}_{\Phi}(i,P_i)\neq \emptyset \Longrightarrow  \widehat{\mathcal P}_{\Psi}(i, P_i)\neq \emptyset$. \medskip
 \end{minipage}
&

  \\ \hline \hline 
  
   \multicolumn{1}{c}{}  \medskip

\end{tabular}
\caption{The Family ${\mathcal{F}}_B$ of Criteria for Comparing Instability}\label{T3}
\end{table} 

Finally, the family ${\mathcal{F}}_C$ includes criteria that compare mechanisms considering information about the blocking students or the preference profiles at which the instability arises. Almost all criteria in this family focus on metrics that depend on the number of blocking students or the number of preference profiles at which mechanisms are unstable. \medskip   

\begin{table}[ht]
\noindent $\,\,$
\begin{tabular}{|lll|}
\hline  
{\bf Symbol}  \quad\quad  \quad\quad  & {\bf Meaning}   & \quad  \\  

\hline\hline

$\Psi \geqslant_{\hbox{\tiny{C1}}} \Phi $  &  
  
\begin{minipage}{11cm}
\medskip
  
\linespread{1}\selectfont 
For all $P\in {\mathcal{P}}^n, \ 
| I_{\Phi}(P) | \leq | I_{\Psi}(P)|.$ \medskip

 \end{minipage}
 
 &
 
 \\ \hline

$\Psi \geqslant_{\hbox{\tiny{C2}}} \Phi $  &  

   \begin{minipage}{11cm}
  \medskip
  
  \linespread{1}\selectfont
  For all $P\in {\mathcal{P}}^{n}, \
I_{\Phi}(P) \neq \emptyset  \Longrightarrow I_{\Psi}(P) \neq \emptyset.$

This property is equivalent to require that $\widehat{\mathcal{P}}^+_\Phi \subseteq \widehat{\mathcal{P}}^+_\Psi$. 
  \medskip

 \end{minipage}
 &
 \\ \hline

 $\Psi \geqslant_{\hbox{\tiny{C3}}} \Phi $  &  

   \begin{minipage}{11.3cm}
  \medskip
  
  \linespread{1}\selectfont
For each $i\in I$ and $P_i  \in {\mathcal{P}}$,\, $\vert \widehat{\mathcal P}_{\Phi}(i,P_i)\vert  \leq  \vert \widehat{\mathcal P}_{\Psi}(i, P_i)\vert.$\medskip    

 \end{minipage}

  &
 
 \\ \hline

 $\Psi \geqslant_{\hbox{\tiny{C4}}} \Phi $  & 
  
\begin{minipage}{11cm}
\medskip
\linespread{1}\selectfont
For each $i\in I$,\, $\vert \widehat{\mathcal{P}}^+_\Phi(i)\vert \leq \vert \widehat{\mathcal{P}}^+_\Psi(i)\vert$.\medskip
\end{minipage}

&
 
\\ \hline

 $\Psi \geqslant_{\hbox{\tiny{C5}}} \Phi $  &  
  
\begin{minipage}{11cm}
\medskip
  
\linespread{1}\selectfont
$\sum_{P\in {\mathcal{P}}^n}| I_{\Phi}(P) | \leq \sum_{P\in {\mathcal{P}}^n}| I_{\Psi}(P)|.$

Equivalently, $\sum_{i\in I} | \widehat{\mathcal P}^+_{\Phi}(i) | \leq \sum_{i\in I} | \widehat{\mathcal P}^+_{\Psi}(i) |$. 

\medskip

 \end{minipage}
 
 &
 
 \\ \hline

 $\Psi \geqslant_{\hbox{\tiny{C6}}} \Phi $  &  
  
\begin{minipage}{11cm}
\medskip
  
\linespread{1}\selectfont
$\vert \widehat{\mathcal{P}}^+_\Phi\vert \leq \vert \widehat{\mathcal{P}}^+_\Psi\vert.$

  \medskip

 \end{minipage}
 
 &

 \\ \hline \hline 
 
  \multicolumn{1}{c}{} \medskip
\end{tabular}
\caption{The Family ${\mathcal{F}}_C$ of Criteria for Comparing Instability}\label{T4}
\end{table}

Given $(I, S, \succ, q)$ and a $\kappa$-stable mechanism $\Phi:{\mathcal{P}}^n\rightarrow {\mathcal{M}}$, consider the following: 
\begin{itemize}
\item $\Phi$ {\bf minimizes instability} on ${\mathscr{S}}^\kappa$ under $\geqslant_{\hbox{\tiny{u}}}$ when $\Psi \geqslant_{\hbox{\tiny{u}}}\Phi$ for every $\Psi\in {\mathscr{S}}^\kappa$. 
\item $\Phi$ {\bf maximizes instability} on ${\mathscr{S}}^\kappa$ under $\geqslant_{\hbox{\tiny{u}}}$  when $\Phi \geqslant_{\hbox{\tiny{u}}}\Psi$ for every $\Psi\in {\mathscr{S}}^\kappa$. 
\end{itemize}

Even though the order induced by $\geqslant_{\hbox{\tiny{u}}}$ is not necessarily complete, minimizing/maximizing instability on ${\bm{\mathscr{S}}^\kappa}$ requires being comparable to any other $\kappa$-stable mechanism. \medskip

Given $(I,S,q)$ and mechanisms $\Phi, \Psi:{\mathcal{P}}^n\rightarrow {\mathcal{M}}$, we say that {\bf{$\boldsymbol{\Phi}$ is fairer than $\boldsymbol{\Psi}$ under $\boldsymbol{\geqslant_{\hbox{\tiny{u}}}}$}} whenever $\Psi \geqslant_{\hbox{\tiny{u}}}  \Phi$ in every school choice context compatible with $(I,S,q)$, and there exists a profile of priority orders $\succ$ such that $\Psi >_{\hbox{\tiny{u}}}  \Phi$ in $(I,S,q,\succ)$. Moreover, {\bf{$\boldsymbol{\Phi}$ is as fair as $\boldsymbol{\Psi}$ under $\boldsymbol{\geqslant_{\hbox{\tiny{u}}}}$}} whenever $\Psi \geqslant_{\hbox{\tiny{u}}}  \Phi$ and $\Phi \geqslant_{\hbox{\tiny{u}}}  \Psi$ in every school choice context compatible with $(I,S,q)$.

The concepts of minimization/maximization of instability are specific to a given school-choice context $(I,S,\succ,q)$, while fairness adopts a broader perspective, encompassing all contexts compatible with a given set of students, a given set of schools, and schools' capacities $(I,S,q)$---these characteristics allow us to determine the preference domain and the set of feasible matchings. \medskip

\section{Instability of \texorpdfstring{$\kappa$}{kappa}-stable mechanisms}\label{S5}

In this section, we will study $\kappa$-stable mechanisms from the perspective of their stability, using the criteria in ${\mathcal{F}}_A\cup {\mathcal{F}}_B\cup {\mathcal{F}}_C$ to compare them. Moreover, we will analyze the characteristics of students who can block a mechanism in ${\mathscr{S}}^\kappa$.

We begin by remarking that only unassigned students can block a $\kappa$-stable mechanism, a property that Bonkoungou and Nesterov (2025, Lemma 2) show for ${\rm{DA}}^\kappa$. Furthermore, we will demonstrate that a student who leaves unassigned due to the truncation of preferences can block all $\kappa$-stable mechanisms. Recall that, by the Rural Hospital Theorem (Roth (1986)), a student $i$ receives a seat in every stable matching of $(I,S,\succ, q, P)$ if and only if ${\rm{DA}}_i(P)\neq s_0$.   \medskip \vspace{0.1cm}

\begin{proposition}\label{PR1} Given $(I,S,\succ,q,P)$ and $\Phi \in {\mathscr{S}}^\kappa$, the following properties hold:
\begin{itemize}
\item[{\bf{(i)}}] If $i$ can block $\Phi(P)$ at $P$, then $\Phi_i(P)=s_0$.  
\item[{\bf{(ii)}}] If $\Phi_{i}(P)=s_0$ and $\mu(i)\in S$ for some $\mu$ stable, then $(i,\mu(i))$ is a blocking pair for $\Phi(P)$.  
\end{itemize}
In particular, $I_\Phi(P)= {\rm{DA}}^\kappa_{s_0}(P)$ as long as $ {\rm{DA}}^\kappa_{s_0}(P) \cap {\rm{DA}}_{s_0}(P)=\emptyset$. \medskip \vspace{0.1cm}
\end{proposition}

\noindent{\sl Proof.} {\bf{(i)}} Suppose that $(i,s)$ is a blocking pair for $\Phi(P)$ at $P$. If $\Phi_i(P)\in S$, then $s$ is acceptable for $i$ under $P^\kappa$. This contradicts the stability of $\Phi(P)$ in $(I,S,\succ, q,P^\kappa)$. Hence, $\Phi_i(P)=s_0$. \medskip

\noindent {\bf{(ii)}} Assume that $\Phi_i(P)=s_0$ and $s:=\mu(i)\neq s_0$ for some stable matching $\mu$. Let $\widetilde{P}_i\in {\mathcal{P}}$ be a preference relation in which $s$ is the only acceptable school. Since $\mu$ is stable under $(\widetilde{P}_i, P_{-i})$, the Rural Hospital Theorem (Roth (1986)) ensures that ${\rm{DA}}_i(\widetilde{P}_i, P_{-i})=s$. Hence, ${\rm{DA}}^\kappa_i(\widetilde{P}_i, P_{-i})\equiv {\rm{DA}}_i(\widetilde{P}^\kappa_i, P^\kappa_{-i})=s$, which implies that $\Phi_i(\widetilde{P}_i, P_{-i})=s$. It follows that $i$ can manipulate $\Phi$ at $P$, because $s=\Phi_i(\widetilde{P}_i, P_{-i})P_i \Phi_i(P)$. Therefore, almost identical arguments to those applied by Bonkoungou and Nesterov (2025) to prove their Theorem 5(i) guarantee that $s\in \widehat{\mathcal{A}}_\Phi(i,P)$.\footnote{In the proof of their Theorem 5(i), ${\rm{DA}}^\kappa$ can be replaced by $\Phi$ because $\Phi_i(P)=s_0$. Moreover, although  they appeal to Roth (1982, Lemma 1) to ensure that ${\rm{DA}}^\kappa(P'_i, P_{-i})=s'$ whenever ${\rm{DA}}^\kappa(P)=s'$ and $s'$ is the only acceptable school under $P'_i$, the Rural Hospital Theorem guarantees that this property remains valid for every $\Phi\in {\mathscr{S}}^\kappa$.} \medskip

Since the Rural Hospital Theorem guarantees that $\Phi_{s_0}(P)={\rm{DA}}^\kappa_{s_0}(P)$, by item (i) we have  $I_\Phi(P)\subseteq {\rm{DA}}^\kappa_{s_0}(P)$. When $ {\rm{DA}}^\kappa_{s_0}(P) \subseteq I\setminus {\rm{DA}}_{s_0}(P)$, item (ii) ensures that ${\rm{DA}}^\kappa_{s_0}(P)\subseteq I_\Phi(P)$. Therefore, $I_\Phi(P)= {\rm{DA}}^\kappa_{s_0}(P)$ as long as $ {\rm{DA}}^\kappa_{s_0}(P) \cap  {\rm{DA}}_{s_0}(P)=\emptyset$.  \hfill $\Box$\\

It follows from \autoref{PR1} that the only source of heterogeneity within the sets of students who can block the different $\kappa$-stable matchings of $(I,S,\succ,q,P)$ is the existence of individuals who are always unassigned, regardless of whether preferences are truncated. Such students could block some $\kappa$-stable matchings but not others (see \autoref{EX1}). However, when no one is left alone in a {\emph{stable}} matching of $(I,S,\succ, q, P)$, we have $I_\Phi(P)={\rm{DA}}^\kappa_{s_0}(P)$ for all $\kappa$-stable mechanism $\Phi$. For instance, it occurs when each student considers all schools admissible and $\vert I\vert \leq \sum_{s\in S} q_s$. \medskip

In a school choice problem $(I,S,\succ, q,P)$, students who can block ${\rm{DA}}^{\rm{S},\kappa}(P)$ are not necessarily the same ones who can block ${\rm{DA}}^{\kappa}(P)$. In fact, as the following example illustrates, ${\rm{DA}}^{\rm{S},\kappa}(P)$ may be stable even when ${\rm{DA}}^\kappa(P)$ is not.\medskip

\begin{example}\label{EX1} Let $(I,S,\succ, q)$ be a school choice context where $I=\{1,2,3,4\}$, $S=\{s_1,s_2,s_3\}$, 
$$\succ_{s_1}:1,4,2,3\quad\quad\quad \succ_{s_2}:3,1,2,4\quad\quad \quad\succ_{s_3}:4,2,1,3
\quad\quad\quad q_{s}=1,\,\,\forall s\in S.$$ 

Let $P=(P_1,P_2,P_3,P_4)\in {\mathcal{P}}^4$ be such that  $$P_1:s_3,s_1,s_2,s_0,\quad \quad\quad P_2:s_1,s_2,s_3,s_0,\quad\quad\quad P_3:s_1,s_2,s_3, s_0,\quad\quad\quad P_4:s_1,s_3,s_2, s_0.$$

Since ${\rm{DA}}^{2}(P)=[(1,s_3), (2,s_0), (3,s_2), (4,s_1)]$ and ${\rm{DA}}^{{\rm{S}}, 2}(P)=[(1,s_1), (2,s_0), (3,s_2), (4,s_3)]$, it follows that $(2,s_3)$ is the only blocking pair for ${\rm{DA}}^{2}(P)$, while ${\rm{DA}}^{\rm{S},2}(P)$ is stable in $(I,S,\succ,q,P)$. Furthermore, as  ${\rm{DA}}(P)={\rm{DA}}^{{\rm{S}}}(P)=[(1,s_1), (2,s_0), (3,s_2), (4,s_3)]$, the only student who can block ${\rm{DA}}^{2}(P)$ is unassigned in every stable matching of $(I,S,\succ,q,P)$.\hfill $\Box$\medskip
\end{example}

As the following result shows, within the class of $\kappa$-stable mechanisms, the mitigation of inefficiency and the reduction of instability are incompatible with each other. That is, if we reduce the inefficiency generated by a mechanism $\Phi\in {\mathscr{S}}^\kappa$ without compromising the $\kappa$-stability, the set of blocking pairs is maintained or expanded. \medskip\vspace{0.1cm}

\begin{proposition}\label{PR2}  Given a school choice context $(I, S, \succ, q)$ and $\kappa\geq 1$, for every pair of mechanisms $\Phi, \Psi \in {\mathscr{S}}^\kappa$ we have $\Psi \geqslant_{\hbox{\tiny{\rm{A1}}}} \Phi$ as long as $\Psi$ Pareto dominates $\Phi$. \medskip\vspace{0.1cm}
\end{proposition}

\noindent{\sl Proof.} Suppose that $\Psi$ Pareto dominates $\Phi$. Given $i\in I$ and $P\in {\mathcal{P}}^n$, we want to prove that $\widehat{\mathcal A}_{\Phi}(i,P) \subseteq  \widehat{\mathcal A}_{\Psi}(i,P)$. Let $s\in \widehat{\mathcal A}_{\Phi}(i,P)$. Hence, $(i,s)$ is a blocking pair for $\Phi(P)$ at $P$. 
Since $\Phi$ is $\kappa$-stable, \autoref{PR1}(i) ensures that $\Phi_i(P)=s_0$. Moreover, the $\kappa$-stability of $\Phi$ and $\Psi$ and the Rural Hospital Theorem (Roth (1986)) imply that $\Psi_i(P)=s_0$. In particular, $s P_i \Psi_i(P)$. 

As a consequence, we have the following: 
\begin{itemize}
\item[-] If $\Psi_s(P)=\Phi_s(P)$, then $(i,s)$ is a blocking pair for $\Psi(P)$ at $P$. Therefore, $s\in \widehat{\mathcal A}_{\Psi}(i,P)$. 
\item[-] If $\Psi_s(P)\neq \Phi_s(P)$, the Rural Hospital Theorem guarantees that $\vert \Phi_s(P)\vert=q_s$. Hence, there exists $j\in \Phi_s(P)$ such that $i\succ_s j$. There are two relevant cases to analyze:
\begin{itemize}
\item[(i)] When $j\in \Psi_s(P)$, $(i,s)$ is a blocking pair for $\Psi(P)$ at $P$. Hence, $s\in \widehat{\mathcal A}_{\Psi}(i,P)$. 
\item[(ii)] When $j\notin \Psi_s(P)$, we claim that there exists $r\in \Psi_s(P)$ such that $j\succ_s r$. Indeed, as $\Psi$ Pareto dominates $\Phi$, the Rural Hospital Theorem ensures that $\Psi_i(P) R^\kappa_i \Phi_i(P)$ for all $i\in I$ and $P\in {\mathcal{P}}^n$, and there exist $j\in I$ and $\widetilde{P}\in {\mathcal{P}}^n$ such that $\Psi_j(\widetilde{P}) \widetilde{P}^\kappa_j \Phi_j(\widetilde{P})$. Since $\Psi_s(P)\neq \Phi_s(P)$, the Decomposition Lemma (Roth and Sotomayor (1990)) guarantees that $s$ strictly prefers $\Phi_s(P)$ to $\Psi_s(P)$ under every preference over groups of students that is responsive to $\succ_s$. In turn, Roth and Sotomayor (1989, Theorem 4) ensure that every student in $\Phi_s(P)$ has a higher priority under $\succ_s$ than every student in $\Psi_s(P)\setminus \Phi_s(P)$. Thus, by choosing $r\in \Psi_s(P)\setminus \Phi_s(P)$ we obtain that $j\succ_s r$. Since $i\succ_s j$, it follows that $(i,s)$ is a blocking pair of $\Psi(P)$ at $P$. Hence, $s\in \widehat{\mathcal A}_{\Psi}(i,P)$. 
\end{itemize}
\end{itemize}
Therefore, $\Psi \geqslant_{\hbox{\tiny{\rm{A1}}}} \Phi$ as long as $\Psi$ Pareto dominates $\Phi$.\hfill $\Box$\\

Given $P\in {\mathcal{P}}$, as  $P^\kappa$ is obtained from $P$ by repositioning the outside option $s_0$, we have $s P^\kappa s'$ if and only if $s P s'$, for all and $s,s' \in S$. Hence, for each pair of $\kappa$-stable mechanisms $\Phi$ and $\Psi$, the Rural Hospital Theorem (Roth, 1986) guarantees that $\Psi$ Pareto dominates $\Phi$ if and only if $\Psi_i(P) R^\kappa_i \Phi_i(P)$ for all $i\in I$ and $P\in {\mathcal{P}}^n$, and $\Psi_j(\tilde{P}) \tilde{P}^\kappa_j \Phi_j(\tilde{P})$ for some $j\in I$ and $\tilde{P}\in {\mathcal{P}}^n$. 

As a consequence, since ${\rm{DA}}^\kappa$ is the student-optimal $\kappa$-stable mechanism, it Pareto dominates any other $\kappa$-stable mechanism. Analogously,  ${\rm{DA}}^{\rm{S}, \kappa}$ is Pareto dominated by any other $\kappa$-stable mechanism. Therefore, the next result follows from \autoref{PR2} and the relationships between the different comparison criteria described in \autoref{F1}.\medskip \vspace{0.1cm}

\begin{theorem}\label{TH0}  Let $(I, S, \succ, q)$ be a school choice context. The following properties hold for every comparison criterion  $\geqslant_{\hbox{\tiny{u}}}\,\in\, {\mathcal{F}}_A\cup {\mathcal{F}}_B \cup {\mathcal{F}}_C$:
\begin{itemize} 
\item ${\rm{DA}}^{\rm{S}, \kappa}$ minimizes instability on ${\mathscr{S}}^\kappa$ under  $\geqslant_{\hbox{\tiny{u}}}$.
\item ${\rm{DA}}^{\kappa}$ maximizes instability on ${\mathscr{S}}^\kappa$ under  $\geqslant_{\hbox{\tiny{u}}}$.
\item Given $\Phi, \Psi \in {\mathscr{S}}^\kappa$, if all students consider $\Psi$ at least as good as $\Phi$, then  $\Psi  \geqslant_{\hbox{\tiny{u}}} \Phi$.\medskip\vspace{0.1cm}
\end{itemize}
\end{theorem}

The following result describes school choice contexts $(I,S,\succ, q)$ where ${\rm{DA}}^{\kappa}$ is more unstable than ${\rm{DA}}^{\rm{S},\kappa}$ for all $\kappa\in \{2,\ldots, \vert S\vert-1 \}$ under every comparison criterion in ${\mathcal{F}}_A\cup {\mathcal{F}}_C$.\medskip\vspace{0.1cm}

\begin{proposition}\label{PR4} Given $(I, S, q)$ such that $\vert S\vert \geq 4$ and $\vert I\vert > \sum_{s\in S} q_s$, there are priority orders $(\succ_s)_{s\in S}$ such that ${\rm{DA}}^\kappa >_{\hbox{\tiny{u}}} {\rm{DA}}^{{\rm{S}},\kappa}$ for all $\kappa\in \{2,\ldots, \vert S\vert-1\}$ and $\geqslant_{\hbox{\tiny{u}}}\,\in {\mathcal{F}}_A \cup {\mathcal{F}}_C$.\medskip\vspace{0.1cm}
\end{proposition}

\noindent {\emph{Proof.}} Assume that $S=\{s_1,\ldots, s_m\}$, where $m\geq 4$. Since $\vert I \vert > \sum_{s\in S} q_s$, the set of students can be partitioned into disjoint sets in such a way that $I=\{1,2,3,4\}\cup I_1 \cup\cdots\cup I_m\cup I_{m+1}$, where $\vert I_r\vert =q_{s_r}-1$ for all $r\in \{1,2,3\}$, $\vert I_r\vert =q_{s_r}$ for all $r\in \{4,\ldots, m\}$,  and $\vert I_{m+1}\vert=\vert I\vert -(\sum_{s\in S} q_s+1)$. Notice that $I_{m+1}$ can be an empty set.

Let $\succ=(\succ_s)_{s\in S}$ be a profile of priority orders such that:
$$\begin{array}{ll}
i \succ_{s_1} 1 \succ_{s_1} 2 \succ_{s_1} j,&\quad\quad \quad \forall i\in I_1,\,\forall j\notin I_1\cup\{1,2\}; \\
i \succ_{s_2} 2 \succ_{s_2} 3  \succ_{s_2} j,&\quad \quad \quad \forall i\in I_2,\,\forall j\notin I_2\cup\{2,3\};\\ 
i \succ_{s_3} 4 \succ_{s_3}  1 \succ_{s_3} j,&\quad \quad\quad \forall i\in I_3,\,\forall j\notin I_3\cup\{4,1\};\\ 
i \succ_{s_r} j,&\quad \quad\quad \forall r\geq 4,\, \forall i\in I_r,\,\forall j\notin I_r. 
\end{array}
$$

Suppose that $\kappa\in \{2,3\}$ and let $P=(P_i)_{i\in I}\in {\mathcal{P}}^n$ be such that
$$\begin{array}{ll}
 P_1:& s_3,s_1,\ldots,s_0,  \\
 P_2:& s_1,s_2,\ldots, s_0,  \\
 P_3:& s_1,s_4,s_3,s_2,\ldots,s_0,  \\
 P_4:& s_2,s_3,\ldots,s_0, \\ 
 P_i:& s_r,\ldots,s_0,\quad\quad \quad\quad\,\,\,  \forall r\in \{1,\ldots, m\},\, \forall  i\in I_r,\\
 P_i:& s_1,\ldots, s_m,s_0,\quad\quad\,\,\,\,\, \forall  i\in I_{m+1}.
\end{array}
$$

It follows that the student-optimal $\kappa$-stable mechanism associates $P$ to the matching 
$$
\begin{array}{lll}
{\rm{DA}}^\kappa_{s_1}(P)=I_1\cup\{2\},&\quad\quad {\rm{DA}}^\kappa_{s_2}(P)=I_2\cup\{4\},&\quad\quad  {\rm{DA}}^\kappa_{s_3}(P)=I_3\cup\{1\},\\ {\rm{DA}}^\kappa_{s_0}(P)=I_{m+1}\cup\{3\},&\quad\quad{\rm{DA}}^\kappa_{s_r}(P)=I_r,\quad\forall r\in \{4,\ldots, m\}, &
\end{array}
$$
while the school-optimal $\kappa$-stable mechanism associates $P$ to the matching 
$$
\begin{array}{lll}
{\rm{DA}}^{\rm{S},\kappa}_{s_1}(P)=I_1\cup\{1\},&\quad\,\,\, {\rm{DA}}^{\rm{S},\kappa}_{s_2}(P)=I_2\cup\{2\},&\quad\,\,\,  {\rm{DA}}^{\rm{S},\kappa}_{s_3}(P)=I_3\cup\{4\},\\ {\rm{DA}}^{\rm{S},\kappa}_{s_0}(P)=I_{m+1}\cup\{3\},&\quad\,\,\,{\rm{DA}}^{\rm{S},\kappa}_{s_r}(P)=I_r,\quad\forall r\in \{4,\ldots, m\}, &
\end{array}
$$

Notice that $(3,s_2)$ is a blocking pair for ${\rm{DA}}^\kappa(P)$ at $P$, and ${\rm{DA}}^{\rm{S},\kappa}(P)$ is stable in $(I,S,\succ, q,P)$. Since \autoref{TH0} ensures that ${\rm{DA}}^\kappa \geqslant_{\hbox{\tiny{C2}}} {\rm{DA}}^{\rm{S},\kappa}$, it follows from $I_{\rm{DA}^\kappa}(P)\neq \emptyset$ and  $I_{\rm{DA}^{\rm{S},\kappa}}(P)= \emptyset$ that ${\rm{DA}}^\kappa >_{\hbox{\tiny{C2}}} {\rm{DA}}^{\rm{S},\kappa}$. Hence, as ${\rm{DA}}^\kappa$ is at least as unstable as ${\rm{DA}}^{\rm{S},\kappa}$ under every comparison criterion (\autoref{TH0}), ${\rm{DA}}^\kappa >_{\hbox{\tiny{u}}} {\rm{DA}}^{\rm{S},\kappa}$ for each $\geqslant_{\hbox{\tiny{u}}}$ more demanding than $\geqslant_{\hbox{\tiny{C2}}}$, which implies that ${\rm{DA}}^\kappa >_{\hbox{\tiny{u}}}{\rm{DA}}^{{\rm{S}},\kappa}$ for all $\geqslant_{\hbox{\tiny{u}}}\,\in {\mathcal{F}}_A \cup {\mathcal{F}}_C$ (see \autoref{F1}).

When $\kappa\in \{4,\ldots, \vert S\vert -1\}$, if we consider a preference profile $\widehat{P}=(\widehat{P}_i)_{i\in I}\in {\mathcal{P}}^n$ such that
$$\begin{array}{ll}
 \widehat{P}_1:& s_5,\ldots, s_{1+\kappa}, s_3,s_1,\ldots,s_0,  \\
 \widehat{P}_2:& s_5,\ldots, s_{1+\kappa}, s_1,s_2,\ldots,s_0,  \\
 \widehat{P}_3:& s_5,\ldots, s_{1+\kappa}, s_1,s_4,s_3,s_2,\ldots,s_0,  \\
 \widehat{P}_4:& s_5,\ldots, s_{1+\kappa},s_2,s_3,\ldots,s_0, \\ 
 \widehat{P}_i:& s_r,\ldots,s_0,\quad\quad \quad\quad\,\,  \forall r\in \{1,\ldots, m\},\, \forall  i\in I_r,\\
 \widehat{P}_i:& s_1,\ldots, s_m,s_0,\quad\quad\,\,\,\,  \forall  i\in I_{m+1},
\end{array}$$
then ${\rm{DA}}^\kappa(\widehat{P})={\rm{DA}}^2(P)$ and  ${\rm{DA}}^{\rm{S},\kappa}(\widehat{P})={\rm{DA}}^{\rm{S},2}(P)$. Therefore, the same arguments made in the previous case allow us to conclude that ${\rm{DA}}^\kappa >_{\hbox{\tiny{u}}}{\rm{DA}}^{{\rm{S}},\kappa}$ for all $\geqslant_{\hbox{\tiny{u}}}\,\in {\mathcal{F}}_A \cup {\mathcal{F}}_C$.\footnote{The arguments made in this proof  still hold when ${\rm{DA}}^\kappa$ and ${\rm{DA}}^{\rm{S},\kappa}$ are restricted to the subdomain in which all schools are considered acceptable by every student.} \hfill $\Box$\\

The following result is a direct consequence of \autoref{TH0} and \autoref{PR4}.\medskip 

\begin{theorem}\label{TH1}
Let $(I,S,q)$ be such that $\vert S\vert \geq 4$ and $\vert I\vert > \sum_{s\in S} q_s$. For each $\kappa\in \{2,\ldots, \vert S\vert -1\}$, ${\rm{DA}}^{\rm{S},\kappa}$ is fairer than ${\rm{DA}}^\kappa$ under every comparison criterion in $ {\mathcal{F}}_A \cup {\mathcal{F}}_C$.\medskip\vspace{0.1cm}
\end{theorem}

\section{Instability versus manipulability}\label{S6}

In this section, we will show that there is a inverse relationship between instability and individual manipulability within the family of $\kappa$-stable mechanisms. In addition, we will link the unassigned students who manipulate a $\kappa$-stable mechanism with those who can block it.\medskip

Chen et al. (2016) compare stable mechanisms with respects to their individual manipulability using the following criterion: {\bf{$\boldsymbol{\Phi}$ is at least as manipulable as $\boldsymbol{\Psi}$}}---denoted by $\boldsymbol{\Phi \geqslant_{\hbox{\tiny{\bf{M1}}}} \Psi}$---when every school that a student $i$ can attain manipulating $\Psi$ at a preference profile $P$ can also be attained by $i$ manipulating $\Phi$ at $P$.\footnote{Pathak and Sönmez (2013) studied the ordinal counterpart of $\geqslant_{\hbox{\tiny{M1}}}$, referred to as 
{\emph{intense and strong manipulability}}.} That is, for every student $i$ and preference profile $P$, if $s:=\Psi_i(P'_i, P_{-i}) P_i \Psi_i(P)$ for some $P'_i\in{\mathcal{P}}$, then  $s=\Phi_i(\widetilde{P}_i, P_{-i})P_i \Phi_i(P)$ for some $\widetilde{P}_i\in {\mathcal{P}}$. 

Furthermore, Moreno-García and Torres-Martínez (2026, Theorem 4) show that a $\kappa$-stable mechanism $\Phi$ is at least as manipulable as another $\kappa$-stable mechanism $\Psi$ under $\geqslant_{\hbox{\tiny{M1}}}$ if and only if $\Psi$ Pareto dominates $\Phi$. Hence, the next property follows from \autoref{TH0}:\medskip
\begin{quote}
{\emph{If $\Phi\geqslant_{\hbox{\tiny{M1}}} \Psi$, then $\Psi \geqslant_{\hbox{\tiny{u}}} \Phi$ under every $\geqslant_{\hbox{\tiny{u}}} \,\in\, {\mathcal{F}}_A \cup {\mathcal{F}}_B \cup {\mathcal{F}}_C$. }}\medskip
\end{quote}

As the following result shows, this inverse relationship between instability and individual manipulability holds even when $\geqslant_{\hbox{\tiny{M1}}}$ is replaced by a weaker measure of manipulability.  \medskip\vspace{0.1cm}

\begin{theorem}\label{TH2}  Let $(I, S, \succ, q)$ be a school choice context and $\Phi, \Psi \in {\mathscr{S}}^\kappa$. Assume that, for every $P\in {\mathcal{P}}^n$, each student $i$ can attain at least as many schools manipulating $\Phi$ at $P$ as manipulating $\Psi$ at $P$. Then, $\Psi\geqslant_{\hbox{\tiny{u}}}\Phi$ under every comparison criterion $\geqslant_{\hbox{\tiny{u}}}\, \in {\mathcal{F}}_A \cup {\mathcal{F}}_B \cup {\mathcal{F}}_C$.\medskip\vspace{0.1cm}
\end{theorem}

\noindent {\emph{Proof.}} Given $\Omega:{\mathcal{P}}^n\rightarrow {\mathcal{M}}$, let ${\mathcal{A}}_\Omega(i,P):=\{s\in S: \,\exists P'_i\in {\mathcal{P}}_i,\,\,s=\Omega_i(P'_i,P_{-i}) P_i \Omega_i(P)\}$ be the set of schools that a student $i$ can attain by manipulating $\Omega$ at $P$. Let $\Phi, \Psi \in {\mathscr{S}}^\kappa$ and assume that $\vert {\mathcal{A}}_\Psi(i,P)\vert \leq \vert {\mathcal{A}}_\Phi(i,P)\vert$ for all $i\in I$ and $P\in {\mathcal{P}}^n$. We want to show that $\Psi \geqslant_{\hbox{\tiny{A1}}}  \Phi$ (see \autoref{F1}). 

By contradiction, suppose that there exist $P\in {\mathcal{P}}^n$ and $i\in I$ such that $\widehat{\mathcal A}_{\Phi}(i,P) \nsubseteq  \widehat{\mathcal A}_{\Psi}(i, P)$. This implies that, for some $s\in S$, $(i,s)$ is a blocking pair for $\Phi(P)$ at $P$, but it is not a blocking pair for $\Psi(P)$ at $P$. In particular, $\Psi_s(P)\neq \Phi_s(P)$, and the Rural Hospital Theorem implies that $\vert\Psi_s(P)\vert=q_s$. In particular, $\Psi_s(P)\setminus \Phi_s(P)$ is a non-empty set. Moreover, as $s\in \widehat{\mathcal A}_{\Phi}(i,P)$ and $s\notin \widehat{\mathcal A}_{\Psi}(i,P)$, there exists $k\in \Phi_s(P)$ such that $i\succ_s k$ and $k'\succ_s k$ for all $k'\in \Psi_s(P)$. Thus, the $\kappa$-stability of $\Phi(P)$ ensures that there exists $j\in \Psi_s(P)\setminus\Phi_s(P)$ such that $\Phi_j(P) P^\kappa_j \Psi_j(P)\equiv s$, which implies that $\Phi_j(P) P_j \Psi_j(P)$. 

By definition, for each $s'\in {\mathcal A}_{\Phi}(j,P)$ there exists $P'_j\in {\mathcal{P}}$ such that $s' =\Phi_j(P'_j, P_{-j}) P_j \Phi_j(P)$. Let $\tilde{P}_j\in {\mathcal{P}}$ be a preference relation under which $s'$ is the only acceptable school. Since the matching $\Phi(P'_j,P_{-j})$ is stable under $(\tilde{P}^\kappa_j,P^\kappa_{-j})$ and $\tilde{P}^\kappa_j=\tilde{P}_j$, the Rural Hospital Theorem guarantees that $\Psi_j(\tilde{P}_j, P_{-j})=s'$. Hence, $s'=\Psi_j(\tilde{P}_j, P_{-j})  P_j \Phi_j(P) P_j \Psi_j(P)$, which implies that $s'\in {\mathcal A}_{\Psi}(j,P)$. As a consequence, ${\mathcal A}_{\Phi}(j,P)\subseteq {\mathcal A}_{\Psi}(j, P)$. We claim that $\overline{s}:=\Phi_j(P)$ belongs to ${\mathcal A}_{\Psi}(j, P)\setminus {\mathcal A}_{\Phi}(j, P)$. Indeed, if $\overline{P}_j\in {\mathcal{P}}$ is a preference relation under which $\overline{s}$ is the only acceptable school, then $\Phi(P)$ continue to be $\kappa$-stable under $(\overline{P}_j, P_{-j})$, and the Rural Hospital Theorem guarantees that $\overline{s}=\Psi_j(\overline{P}_j, P_{-j})$. Since $\overline{s} P_j \Psi_j(P)$, it follows that $\overline{s}\in {\mathcal A}_{\Psi}(j, P)$, and it is evident that $\overline{s}\notin {\mathcal A}_{\Phi}(j, P)$. 
Therefore, $\vert {\mathcal A}_{\Phi}(j,P)\vert <  \vert {\mathcal A}_{\Psi}(j, P)\vert $. A contradiction.\hfill $\Box$

$\,$

Given a mechanism $\Phi:{\mathcal{P}}^n\rightarrow {\mathcal{M}}$, let $\boldsymbol{M_\Phi(P)}$ be the {\bf{set of students who can manipulate $\boldsymbol{\Phi}$ at $\boldsymbol{P}$}}. That is, $i\in M_\Phi(P)$ if and only if there exists $P'_i\in {\mathcal{P}}$ such that $\Phi(P'_i, P_{-i}) P_i \Phi(P)$. 

Since no student can manipulate ${\rm{DA}}$ (Dubins and Freedman (1981), Roth (1982)), anyone who manipulates ${\rm{DA}}^\kappa$ at $P$ is unassigned at ${\rm{DA}}^{\kappa}(P)$ (see Pathak and S\"{o}nmez (2013)).  Moreover, the  {\emph{unassigned}} students who manipulate a $\kappa$-stable mechanism $\Phi$ at $P$ coincide with the students who manipulate ${\rm{DA}}^\kappa$ at $P$ (Sirguiado (2024)). Therefore, for every mechanism $\Phi\in {\mathscr{S}}^\kappa$ we have $$M_\Phi(P)\cap \Phi_{s_0}(P)=M_{{\rm{DA}}^\kappa}(P)\subseteq {\rm{DA}}^\kappa_{s_0}(P).$$

From the perspective of the relationship between blocking students and manipulating students, Bonkoungou and Nesterov (2025) show the following properties for each $\kappa>1$:
\begin{itemize}
\item If a student $i$ can manipulate ${\rm{DA}}^\kappa$ at $P$ to attain a school $s$, then $(i,s)$ is a blocking pair for ${\rm{DA}}^{\kappa}(P)$ at $P$.\footnote{Although Bonkoungou and Nesterov (2025) only claim that every manipulating student of ${\rm{DA}}^\kappa$ is a blocking student of it, the proof of their Theorem 5 is more informative.} In particular, $M_{{\rm{DA}}^\kappa}(P)\subseteq I_{{\rm{DA}}^\kappa}(P)$.
\item There are school choice problems in which $M_{{\rm{DA}}^\kappa}(P)\subsetneq I_{{\rm{DA}}^\kappa}(P)$.
\item $M_{{\rm{DA}}^\kappa}(P)= I_{{\rm{DA}}^\kappa}(P)$ whenever all schools have the same priority order.\medskip
\end{itemize}

The next result extends these properties to ${\mathscr{S}}^\kappa$, determining sufficient conditions to ensure that the set of blocking students of a $\kappa$-stable mechanism coincides with the set of unassigned students who can manipulate it. In particular, it is shown that the students who can block ${\rm{DA}}^{\rm{S},\kappa}(P)$ at $P$ are the same ones who can manipulate ${\rm{DA}}^\kappa$ at $P$. \medskip\vspace{0.1cm}

\newpage

\begin{proposition}\label{PR5}  Given a school choice context $(I, S, \succ, q)$ and $P \in {\mathcal{P}}^n$, it holds that:
\begin{itemize}
\item[{\bf{(i)}}] If $i$ can manipulate a $\kappa$-stable mechanism $\Phi$ at $P$ to attain $s$ and $\Phi_i(P)=s_0$, then $(i,s)$ is a blocking pair of $\Phi(P)$ at $P$. In particular, $M_\Phi(P)\cap \Phi_{s_0}(P)\subseteq I_{\Phi}(P)$.
\item[{\bf{(ii)}}] If $(i,s)$ is a blocking pair of ${\rm{DA}}^{\rm{S},\kappa}(P)$ at $P$, then $i$ can manipulate ${\rm{DA}}^{\rm{S},\kappa}$ at $P$ to attain $s$. Furthermore, $I_{{\rm{DA}}^{\rm{S},\kappa}}(P)=M_{{\rm{DA}}^{\rm{S},\kappa}}(P)\cap {\rm{DA}}^{\rm{S},\kappa}_{s_0}(P)=M_{{\rm{DA}}^{\kappa}}(P)$.
\item[{\bf{(iii)}}] Suppose that $(\succ,q)$ is Ergin-acyclic.\footnote{Recall that $(\succ,q)$ has an {\bf{Ergin-cycle}} when there are students $i,j,k$ and schools $s_1,s_2$ such that $i\succ_{s_1} j \succ_{s_1} k$, $k\succ_{s_2} i$, and for some (possible empty) sets $I_1,I_2\subseteq I\setminus \{i,j,k\}$, with $\vert I_1\vert = q_{s_1}-1$ and $\vert I_2\vert = q_{s_2}-1$, it holds that $h\succ_{s_1} j$ for all $h\in I_1$ and $h\succ_{s_2} i$ for all $h\in I_2$.} If $(i,s)$ is a blocking pair of ${\rm{DA}}^{\kappa}(P)$ at $P$, then $i$ can manipulate ${\rm{DA}}^{\kappa}$ at $P$ to attain $s$. Therefore, $I_{{\rm{DA}}^\kappa}(P)=M_{{\rm{DA}}^\kappa}(P)$.\medskip
\end{itemize}
\end{proposition}

\noindent {\emph{Proof.}} {\bf{(i)}} The result follows from 
almost identical arguments to those applied by Bonkoungou and Nesterov (2025) to prove their Theorem 5(i) (see details in footnote 4).\medskip  

\noindent {\bf{(ii)}} Given $s\in S$ such that $(i,s)$ is a blocking pair of ${\rm{DA}}^{\rm{S},\kappa}(P)$ at $P$, \autoref{PR1}(i) guarantees that ${\rm{DA}}_i^{\rm{S},\kappa}(P)=s_0$. Let $P'_i\in {\mathcal{P}}$ be such that $s$ is the only acceptable school. We claim that ${\rm{DA}}^{\rm{S},\kappa}_i(P'_i, P_{-i})=s$. Indeed, if ${\rm{DA}}^{\rm{S},\kappa}_i(P'_i, P_{-i})\neq s$, then ${\rm{DA}}^{\rm{S},\kappa}_i(P'_i, P_{-i})=s_0$, and the non-bossiness of ${\rm{DA}}^{\rm{S}}$ (Afacan and Dur (2017)) ensures that ${\rm{DA}}^{\rm{S},\kappa}(P'_i, P_{-i})={\rm{DA}}^{\rm{S},\kappa}(P)$. Hence, $(i,s)$ is a blocking pair of ${\rm{DA}}^{\rm{S},\kappa}(P'_i, P_{-i})$ at $(P'_i, P_{-i})$, which contradicts the $\kappa$-stability of ${\rm{DA}}^{\rm{S},\kappa}$. 

Since $(i,s)$ is a blocking pair of ${\rm{DA}}^{\rm{S},\kappa}(P)$ at $P$ and ${\rm{DA}}^{\rm{S},\kappa}_i(P'_i, P_{-i})=s$, we obtain that ${\rm{DA}}^{\rm{S},\kappa}_i(P'_i, P_{-i})P_i {\rm{DA}}^{\rm{S},\kappa}_i(P)$. Hence, $i$ can manipulate ${\rm{DA}}^{\rm{S},\kappa}$ at $P$ to attain $s$. We conclude that $I_{{\rm{DA}}^{\rm{S},\kappa}}(P)\subseteq  M_{{\rm{DA}}^{\rm{S},\kappa}}(P) \cap {\rm{DA}}^{\rm{S},\kappa}_{s_0}(P)$. Therefore, it follows from the previous item that $I_{{\rm{DA}}^{\rm{S},\kappa}}(P)=M_{{\rm{DA}}^{\rm{S},\kappa}}(P) \cap {\rm{DA}}^{\rm{S},\kappa}_{s_0}(P)$. The strategy-proofness of ${\rm{DA}}$ ensures that $M_{{\rm{DA}}^\kappa}(P)\subseteq {\rm{DA}}^\kappa_{s_0}(P)$ (see Pathak and S\"{o}nmez, 2013, proof of Proposition 2). Hence, by Sirguiado (2024, Proposition 1(i)), $M_{\Phi}(P)\cap \Phi_{s_0}(P)= M_{{\rm{DA}}^\kappa}(P)$ for all $\Phi\in {\mathscr{S}}^{\kappa}$. In particular, $M_{{\rm{DA}}^{\rm{S},\kappa}}(P) \cap {\rm{DA}}^{\rm{S},\kappa}_{s_0}(P)= M_{{\rm{DA}}^\kappa}(P)$.

\medskip

\noindent {\bf{(iii)}} When $(\succ, q)$ is Ergin-acyclic, ${\rm{DA}}$ is non-bossy in ${\mathcal{P}}^n$ (Ergin (2002)). Therefore, the result follows by the same arguments applied to show item (ii), with ${\rm{DA}}^{\rm{S},\kappa}$ replaced by ${\rm{DA}}^\kappa$. \hfill $\Box$\\

The next result shows that all $\kappa$-stable mechanisms have the same set of blocking students when school priority orders are sufficiently homogeneous, in the sense that $(\succ,q)$ is Ergin-acyclic.\medskip

\begin{corollary}\label{C1}  Let $(I, S, \succ, q)$ be a school choice context. Given a preference profile $P$ such that $M_{{\rm{DA}}^\kappa}(P) =  I_{\rm{DA}^\kappa}(P)$, the following sets coincide for every $\kappa$-stable mechanism $\Phi$:
\begin{itemize}
\item The students who can block $\Phi(P)$ at $P$. 
\item The unassigned students who can manipulate $\Phi$ at $P$. 
\item The students who can manipulate ${\rm{DA}}^\kappa$ at $P$. 
\end{itemize}
In particular, $I_\Phi(P)=M_\Phi(P)\cap \Phi_{s_0}(P)=M_{{\rm{DA}}^\kappa}(P)$ when $(\succ,q)$ is Ergin-acyclic.
\end{corollary}

\noindent {\emph{Proof.}} For every $\Phi\in {\mathscr{S}}^\kappa$ we have that
\begin{eqnarray*}
I_{\rm{DA}^\kappa}(P)&\supseteq& I_{\Phi}(P)\quad\quad\quad\quad\quad\quad\quad\,\, \quad \,\mbox{[By \autoref{TH0}, because ${\rm{DA}}^\kappa \geqslant_{\hbox{\tiny{A3}}} \Phi$]}\\
&\supseteq& M_\Phi(P)\cap \Phi_{s_0}(P)\,\,\,\,\quad\quad \quad \,\mbox{[\autoref{PR5}(i)]}\\
&=& M_{{\rm{DA}}^\kappa}(P)\cap {\rm{DA}}^\kappa_{s_0}(P)\,\,\,\, \quad  \,\,\mbox{[Sirguiado (2024)]}\\
 & = & M_{{\rm{DA}}^\kappa}(P)\quad\quad\quad\quad\quad  \quad\quad\mbox{[Pathak and S\"{o}nmez (2013)]}
\end{eqnarray*}

Therefore, $M_{{\rm{DA}}^\kappa}(P)  =   I_{\rm{DA}^\kappa}(P)$ implies that $I_{\Phi}(P) = M_\Phi(P)\cap \Phi_{s_0}(P)=M_{{\rm{DA}}^\kappa}(P)$. Notice that, $M_{{\rm{DA}}^\kappa}(P)  =   I_{\rm{DA}^\kappa}(P)$ as long as $(\succ,q)$ is Ergin-acyclic (see \autoref{PR5}(iii)). \hfill $\Box$\\

The following Venn diagram summarizes \autoref{PR1} and \autoref{PR5}. Within the family of $\kappa$-stable mechanisms, it illustrates the relationship between blocking students, manipulating students, and unassigned students when $(\succ, q)$ is Ergin-cyclic and $\vert I\vert \geq \sum_{s\in S} q_s$.\footnote{In the appendix, we provide an example in which the 11 regions defined in this Venn diagram are non-empty.}

\begin{figure}[ht]
\vspace{0.2cm}
\begin{tikzpicture}[scale=0.95, 
    node distance=3cm,
    every node/.style={font=\large}
]

\draw[draw=red, fill={rgb:red,2.5;white,18}, fill opacity=0.5, line width=2pt, rounded corners=5pt] (0.3,-0.3) rectangle (9.7,-4);
\draw[draw=blue, fill={rgb:blue,2.5;white,18}, fill opacity=0.5, line width=1pt, rounded corners=5pt] (0.6,-1) rectangle (9.4,-4);
\draw[draw=black, fill={rgb:black,2.5;white,18}, fill opacity=0.3, line width=1pt, rounded corners=5pt] (1.2,-2.4) rectangle (8.8,-6);
\draw[draw=brown, fill={rgb:brown,2.5;white,18}, fill opacity=0.5, line width=0.5pt, rounded corners=5pt]  (1.2,-2.4) rectangle (8.8,-5);
\draw[draw=green, fill={rgb:green,2.5;white,18}, fill opacity=0.5, line width=0.5pt, rounded corners=5pt]  (0.9,-1.7) rectangle (9.1,-4);
\draw[draw=yellow, fill={rgb:yellow,2.5;white,10}, fill opacity=0.5, line width=1pt, dashed]
    (1.2,-4) 
    {[rounded corners=5pt] -- (1.2,-2.4) -- (8.8,-2.4)} 
    {[sharp corners] -- (8.8,-4)} 
    -- cycle;
\draw[draw=violet, fill={rgb:violet,2.5;white,18}, fill opacity=0.2, line width=1pt] (-0.5,-4.7) {[rounded corners=10pt]-- (5,-2.5)} -- (10.5,-8.3) -- (10.5,-9) -- (-0.5,-9) -- cycle;
\draw[line width=1pt] (-0.5,0.5) rectangle (10.5,-9);

\node (A) at (10,0.1) {$\boldsymbol{I}$};
\node (B) at (2.1,-5.7) {{\tiny{$M_{{\rm{DA}}^{\rm{S},\kappa}}(P)$}}};
\node (C) at (1.8,-4.75) {{\tiny{$M_{\Phi}(P)$}}};
\node (D1) at (7.2,-2.8) {{\tiny{$M_{{\rm{DA}}^\kappa}(P)=I_{{\rm{DA}}^{\rm{S},\kappa}}(P)$}}};
\node (E) at (8.5,-2) {{\tiny{$I_{\Phi}(P)$}}};
\node (F) at (8.7,-1.3) {{\tiny{$I_{{\rm{DA}}^{\kappa}}(P)$}}};
\node (G) at (7.5,-0.6) { {\tiny{$ {\rm{DA}}^{\rm{S},\kappa}_{s_0}(P)=\Phi_{s_0}(P)={\rm{DA}}^{\kappa}_{s_0}(P)$}}};
\node (X) at (9.5,-8.6) {{\tiny{$I\setminus{\rm{DA}}_{s_0}(P)$}}};

\end{tikzpicture}
\medskip \medskip
    \caption{Instability versus Individual Manipulability}\label{F3}
    \footnotesize
\begin{minipage}{13cm}
\begin{spacing}{1} 
\begin{center}
\justifying
\vspace{0.3cm}
A graphical summary of \autoref{PR1} and \autoref{PR5} when $(\succ,q)$ is Ergin-cyclic, $I>\sum_{s\in S} q_s$, and $\Phi\in {\mathscr{S}}^{\kappa}\setminus \{ {\rm{DA}}^{{\rm{S}},\kappa}, {\rm{DA}}^\kappa\}$. Notice that,  $M_{\rm{DA}^{\kappa}}(P)\subseteq M_\Phi(P)\subseteq M_{\rm{DA}^{{\rm{S}},\kappa}}(P)$ (see Moreno-García and Torres-Martínez (2026)). By \autoref{C1}, the blue, green, and yellow regions coincide when $(\succ,q)$ is Ergin-acyclic.  
\end{center}
\end{spacing}
\end{minipage}
\end{figure}
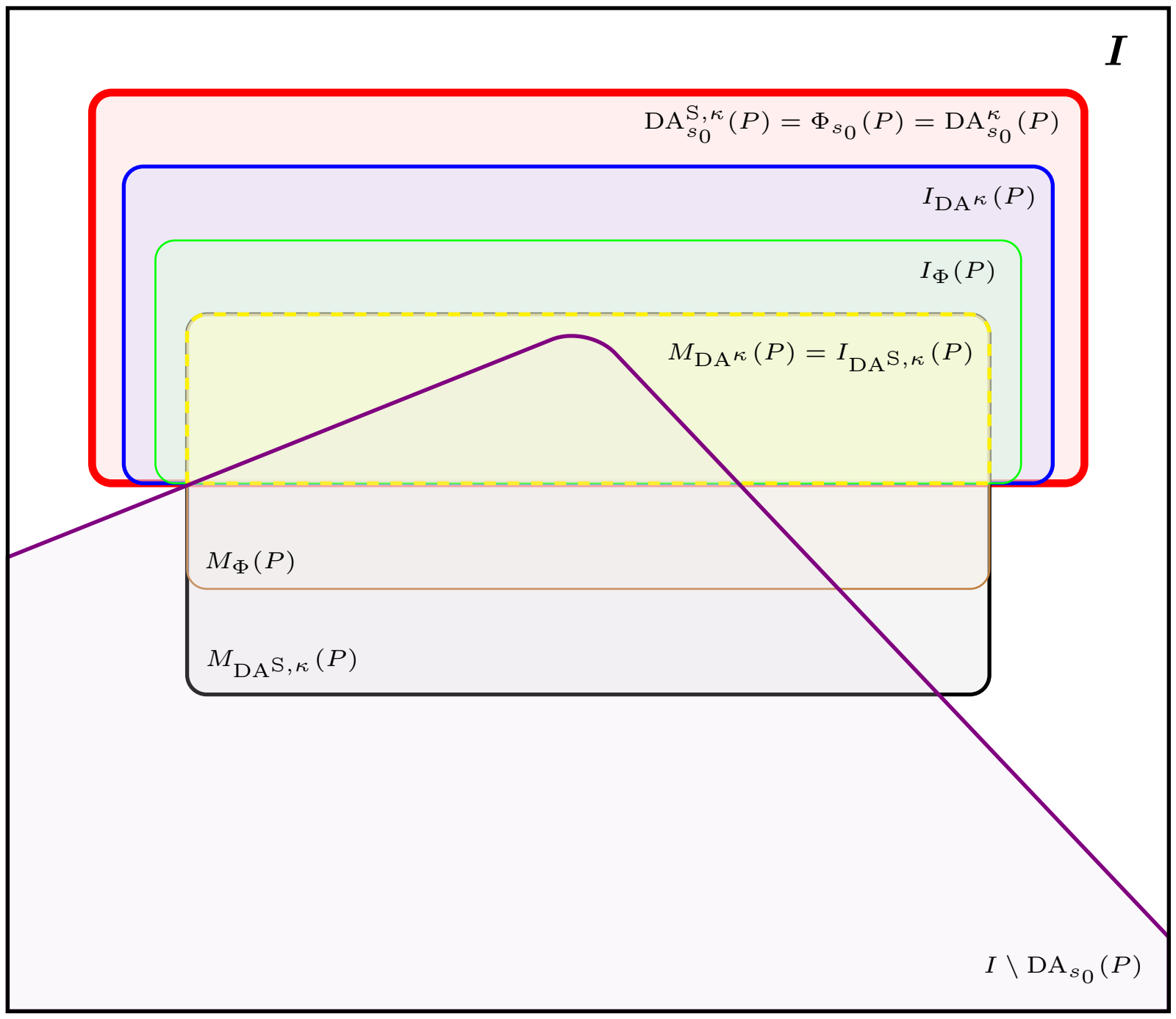

Given $(I,S,\succ, q)$ and $\kappa\in \{1,\ldots, \vert S\vert-1\}$, the strategy-proofness of ${\rm{DA}}$ guarantees that only unassigned students can manipulate ${\rm{DA}}^\kappa$ (see Pathak and S\"{o}nmez (2013)), while \autoref{PR5} ensures that every school they can reach through manipulation can also be reached through blocking. Therefore, students harmed by preference truncation need not worry about how to manipulate ${\rm{DA}}^\kappa$, which may be difficult to determine. Instead, it is sufficient for them to report their true preferences and then claim that their priorities have been violated at a school, or that seats remain available at a school they consider acceptable.\\

\section{On the informativeness of criteria in \texorpdfstring{$\mathcal{F}_A \cup \mathcal{F}_B \cup \mathcal{F}_C$}{F\_A ∪ F\_B ∪ F\_C}}\label{S7}

In this section, we will show that the heterogeneity of school priority orders is fundamental to ensuring that a comparative criterion can distinguish among $\kappa$-stable mechanisms.\medskip

Given a school choice context $(I, S, \succ, q)$, a comparative criterion $\geqslant_{\hbox{\tiny{u}}}$ is {\bf{informative within $\boldsymbol{{\mathscr{S}}^\kappa}$}} when at least two $\kappa$-stable mechanisms are distinguishable, in the sense that one of them is more unstable than the other under $\geqslant_{\hbox{\tiny{u}}}$. On the other hand, $\geqslant_{\hbox{\tiny{u}}}$ is {\bf{uninformative within $\boldsymbol{{\mathscr{S}}^\kappa}$}} when for every pair of mechanisms $\Psi, \Phi\in {\mathscr{S}}^\kappa$ we have $\Psi \geqslant_{\hbox{\tiny{u}}} \Phi$ and $\Phi \geqslant_{\hbox{\tiny{u}}} \Psi$.

Although there are school choice contexts where every criterion in ${\mathcal{F}}_A \cup {\mathcal{F}}_C$ is informative within ${\mathscr{S}}^\kappa$ (see \autoref{PR4}), the next result shows that no comparison criterion is informative when $(\succ, q)$ is Ergin-acyclic, a condition that strongly restricts the heterogeneity of priority orders (see Ergin (2002)). Furthermore, independently of the characteristics of $(\succ,q)$, the comparison criteria in ${\mathcal{F}}_B$ are uninformative within ${\mathscr{S}}^\kappa$.\medskip

\begin{proposition}\label{PR6} 
Given $(I, S, \succ, q)$ and $\kappa\geq 1$, the following properties hold:
\begin{itemize}
\item[{\bf{(i)}}] If $(\succ,q)$ is Ergin-acyclic, then
every criterion in ${\mathcal{F}}_A\cup{\mathcal{F}}_B\cup{\mathcal{F}}_C$ is uninformative within ${\mathscr{S}}^\kappa$.
\item[{\bf{(ii)}}] Every criterion in ${\mathcal{F}}_B$ is uninformative within ${\mathscr{S}}^\kappa$.
\end{itemize}

Therefore, for each $(I,S,q)$ and $\kappa\geq 1$, every $\kappa$-stable mechanism is as fair as any other under the comparison criteria in ${\mathcal{F}}_B$.\medskip
\end{proposition}

\noindent {\emph{Proof.}} {\bf{(i)}} Fix ${\mathcal{P}}\in {\mathcal{P}}^n$ and $i\in I$. By the Rural Hospital Theorem (Roth (1986)), ${\rm{DA}}^\kappa_i(P)\neq s_0$ if and only if ${\rm{DA}}^{\rm{S},\kappa}_i(P)\neq s_0$. 
Since $i$ can block a $\kappa$-stable mechanism at $P$ only when she is unassigned (\autoref{PR1}(i)), when ${\rm{DA}}^\kappa_i(P)\neq s_0$, we have that $\widehat{\mathcal{A}}_{\rm{DA}^\kappa}(i,P)=\emptyset=\widehat{\mathcal{A}}_{\rm{DA}^{\rm{S},\kappa}}(i,P)$. On the other hand, when ${\rm{DA}}^\kappa_i(P)= s_0$, the absence of Ergin-cycles implies that (see \autoref{PR5})  $$\widehat{\mathcal{A}}_{\rm{DA}^\kappa}(i,P)=\mathcal{A}_{\rm{DA}^{\kappa}}(i,P),\quad\quad\quad \widehat{\mathcal{A}}_{\rm{DA}^{\rm{S},\kappa}}(i,P)=\mathcal{A}_{\rm{DA}^{\rm{S},\kappa}}(i,P),$$ where $\mathcal{A}_{\Phi}(i,P)$ is the set of schools that student $i$ can attain by manipulating $\Phi$ at $P$. By \autoref{TH0}, $\widehat{\mathcal{A}}_{\rm{DA}^\kappa} (i,P)\supseteq \widehat{\mathcal{A}}_{\rm{DA}^{\rm{S},\kappa}}(i,P)$, while Moreno-García and Torres-Martínez (2026, Theorem 1) implies that $\mathcal{A}_{\rm{DA}^\kappa} (i,P)\subseteq \mathcal{A}_{\rm{DA}^{\rm{S},\kappa}}(i,P)$. Hence $\widehat{\mathcal{A}}_{\rm{DA}^\kappa}(i,P)= \widehat{\mathcal{A}}_{\rm{DA}^{\rm{S},\kappa}}(i,P).$

We conclude that $\widehat{\mathcal{A}}_{\rm{DA}^\kappa}(i,P)= \widehat{\mathcal{A}}_{\rm{DA}^{\rm{S},\kappa}}(i,P)$ for all $i\in I$ and $P\in {\mathcal{P}}^n$. This property and \autoref{TH0} guarantee that every comparative criterion is uninformative within ${\mathscr{S}}^\kappa$.\medskip

\noindent {\bf{(ii)}} Let $\Psi$ and $\Phi$ be $\kappa$-stable mechanisms. Given $i\in I$ and $P_i\in {\mathcal{P}}$, suppose that $s\in \widehat{\mathcal{A}}^+_\Phi(i,P_i)$. Hence, there exists $P_{-i}\in {\mathcal{P}}^{n-1}$ such that $(i,s)$ is a blocking pair for $\mu=\Phi(P_i, P_{-i})$ at $(P_i, P_{-i})$. Let $\widetilde{P}_{-i}:=(\widetilde{P}_j)_{j\in I\setminus \{i\}}\in {\mathcal{P}}^{n-1}$ be such that, for every $j\in I\setminus \{i\}$, $\mu(j)$ is the best alternative under $\widetilde{P}_j$ and the only acceptable one when it is a school. Since $\mu$ is $\kappa$-stable under $(P_i, \widetilde{P}_{-i})$, the Rural Hospital Theorem implies that $\Psi(P_i, \widetilde{P}_{-i})=\mu$, which in turn ensures that $(i,s)$ is a blocking pair for $\Psi(P_i, \widetilde{P}_{-i})$ at $(P_i, \widetilde{P}_{-i})$. Hence, $s\in \widehat{\mathcal{A}}^+_\Psi(i,P_i)$. Therefore, $\Psi \geqslant_{\hbox{\tiny{u}}} \Phi$ for all $\geqslant_u\,\in {\mathcal{F}}_B$ (see \autoref{F1}). Since $\Psi$ and $\Phi$ are arbitrary, we conclude that every $\geqslant_u\, \in {\mathcal{F}}_B$ is  uninformative within ${\mathscr{S}}^\kappa$.\hfill $\Box$\\

Despite the uninformativeness of the criteria in ${\mathcal{F}}_B$ within the family of $\kappa$-stable mechanisms, given $\rho,\kappa\in \{1,\ldots, \vert S\vert -1\}$ with $\rho<\kappa$, they will allow us to distinguish $\rho$-stable mechanisms from $\kappa$-stable mechanisms in terms of their stability (see \autoref{S8}). Furthermore, the comparison criteria in ${\mathcal{F}}_B$ will also allow us to distinguish each $\kappa$-stable mechanism from the well-known {\emph{immediate acceptance mechanism}} and its truncated versions (see \autoref{S9}).\\

\section{Comparing \texorpdfstring{$\mathscr{S}^\kappa$}{S\^{}κ} and \texorpdfstring{$\mathscr{S}^\rho$}{S\^{}ρ}}\label{S8}

In this section, we will study the effect on stability of an increase in preference truncation, by comparing mechanisms in ${\mathscr{S}}^\kappa$ with mechanisms in ${\mathscr{S}}^\rho$, where $\kappa >\rho$. 

This matter was previously addressed by Bonkoungou and Nesterov (2025, Theorem 1), who demonstrated that for every $(I,S,q)$ such that $\vert I\vert > \sum_{s\in S} q_s$, the mechanism ${\rm{DA}}^{\kappa}$ is fairer than the mechanism ${\rm{DA}}^\rho$ under $\geqslant_{\hbox{\tiny{\rm{C1}}}}$ and $\geqslant_{\hbox{\tiny{\rm{C2}}}}$ for all $\kappa, \rho \in \{1,\ldots, \vert S\vert -1\}$ such that $\kappa>\rho$.\footnote{To ensure that $\Phi$ is fairer than $\Psi$ under $\geqslant_{\hbox{\tiny{u}}}$, it is essential to identify priorities $\succ$ such that $\Psi >_{\hbox{\tiny{u}}} \Phi$ in $(I,S,\succ,q)$. Given $\kappa,\rho\in \{1,\ldots, \vert S\vert-1\}$ such that $\kappa>\rho$, Bonkoungou and Nesterov (2025) show that ${\rm{DA}}^\rho >_{\hbox{\tiny{C2}}} {\rm{DA}}^\kappa$ for some school choice contexts $(I,S,\succ,q)$ where $\vert I\vert > \vert S \vert$ and $q_s=1$ for all $s\in S$. Their arguments can be readily adapted  to more general capacities, provided that $\vert I\vert >\sum_{s\in S} q_s$ holds.} 

We will complement these properties by showing that, under the comparison criteria in ${\mathcal{F}}_B$, a reduction in the number of schools that students can report increases the instability of every truncated stable mechanisms. In what follows, given $(I,S,\succ,q)$, we denote by $\boldsymbol{T_s}$ the set of {\bf{$\boldsymbol{q_s}$ students with highest priority under $\boldsymbol{\succ_s}$}}.\medskip

\begin{proposition}\label{PR7} Given a school choice context $(I, S, \succ, q)$ and $\kappa,\rho \in \{1,\ldots, \vert S\vert\}$ such that $\kappa>\rho $, the following properties hold for every comparison criterion $\geqslant_{\hbox{\tiny{u}}}\,\in {\mathcal{F}}_B$:
\begin{itemize}
\item[{\bf{(i)}}] Each $\rho$-stable mechanism is at least as unstable as each $\kappa$-stable mechanism under $\geqslant_{\hbox{\tiny{u}}}$.
\item[{\bf{(ii)}}] If there are schools $\{s_1,\ldots, s_{\rho+1}\}\subseteq S$ such that  $$T_{s_{\rho+1}}\setminus \bigcup_{r=1}^\rho\, T_{s_r}\neq \emptyset,\quad\quad\,\,\mbox{and}\quad\quad\quad \{T_{s_1},\ldots, T_{s_\rho}\}\,\,\mbox{are disjoint sets}, $$
then $\Psi >_{\hbox{\tiny{u}}}  \Phi$ for all $\Psi \in \mathscr{S}^\rho$ and $\Phi \in \mathscr{S}^\kappa$. In particular, when $\{T_s\}_{s\in S}$ are disjoint sets, every $\rho$-stable mechanism is more unstable than every $\kappa$-stable mechanism under $\geqslant_{\hbox{\tiny{u}}}$. \medskip 
\end{itemize}
\end{proposition}

\noindent {\emph{Proof.}} {\bf{(i)}} Let $\Psi\in {\mathscr{S}}^\rho$ and $\Phi\in {\mathscr{S}}^\kappa$. Given $i\in I$ and $P_i\in {\mathcal{P}}$, if $s\in \widehat{\mathcal{A}}^+_{\Phi}(i,P_i)$, then there exists $P_{-i}\in {\mathcal{P}}^{n-1}$ such that $(i,s)$ is a blocking pair for $\mu:=\Phi(P_i, P_{-i})$ at $(P_i, P_{-i})$. Hence, $\mu(i)=s_0$ (see \autoref{PR1}). Let $\widetilde{P}_{-i}:=(\widetilde{P}_j)_{j\in I\setminus \{i\}}\in {\mathcal{P}}^{n-1}$ be such that, for every $j\in I\setminus \{i\}$, $\mu(j)$ is the best alternative under $\widetilde{P}_j$ and the only acceptable one when it is a school. Since $\widetilde{P}^\rho_{-i}=\widetilde{P}_{-i}$, the matching $\mu$ is stable at $(P^\rho_i, \widetilde{P}^\rho_{-i})$, because $\rho<\kappa$. Moreover, the Rural Hospital Theorem (Roth (1986)) guarantees that $\Psi(P_i, \widetilde{P}_{-i})=\mu$, which implies that $s\in \widehat{\mathcal{A}}^+_{\Psi}(i,P_i)$. Thus, $\widehat{\mathcal{A}}^+_{\Phi}(i,P_i)\subseteq \widehat{\mathcal{A}}^+_{\Psi}(i,P_i)$. Since $i$ and $P_i$ are arbitrary, it follows that $\Psi \geqslant_{\hbox{\tiny{u}}} \Phi$.  \medskip

\noindent {\bf{(ii)}} Fix $\Psi\in {\mathscr{S}}^\rho$ and $\Phi\in {\mathscr{S}}^\kappa$. Let $h\in T_{s_{\rho+1}}\setminus \bigcup_{r=1}^\rho\, T_{s_r}   $ and $P_{h}:s_1,\ldots, s_\rho, s_{\rho+1},s_0,\ldots$. Since $P^\kappa_{h}=P_{h}$,  it holds that $\widehat{\mathcal{A}}^+_{\Phi}(h,P_{h})=\emptyset$. We claim that $\widehat{\mathcal{A}}^+_{\Psi}(h,P_h)\neq \emptyset$. Indeed, if $P_{-h}=(P_i)_{i\in I\setminus \{h\}}$ is such that $s_r$ is the best school under $P_i$ for all $i\in T_{s_r}$ and $r\in \{1,\ldots, \rho\}$, then the $\rho$-stability of $\Psi$ and $h\notin \bigcup_{r=1}^\rho \, T_{s_r}$ implies that $\Psi_h(P_h, P_{-h})=s_0$. Since $h\in T_{s_{\rho+1}}$, $(h,s_{\rho+1})$ is a blocking pair for $\Psi(P_h, P_{-h})$ at $(P_h, P_{-h})$. Hence, $s_{\rho+1}\in \widehat{\mathcal{A}}^+_{\Psi}(h,P_h)$, and $\Psi \geqslant_{\hbox{\tiny{u}}} \Phi$ ensures that $\Psi >_{\hbox{\tiny{\rm{u}}}} \Phi$. 
\hfill $\Box$\\

Focusing on ${\rm{DA}}^{\rm{S},\kappa}$ instead of ${\mathscr{S}}^\kappa$, analogous properties to those shown on \autoref{PR7} hold for $\geqslant_{\hbox{\tiny{C1}}},\,\geqslant_{\hbox{\tiny{C2}}},\, \geqslant_{\hbox{\tiny{C5}}}$, and  $\geqslant_{\hbox{\tiny{C6}}}$. Indeed, under these comparison criteria, every $\rho$-stable mechanism is at least as unstable as ${\rm{DA}}^{\rm{S},\kappa}$ whenever $\kappa>\rho$. Essentially, since ${\rm{DA}}^\kappa$ has an equal or smaller number of {\emph{manipulating
students}} than ${\rm{DA}}^\rho$ (see Bonkoungou and Nesterov (2023)), this property follows from \autoref{TH0} and the coincidence between $M_{{\rm{DA}}^\kappa}(P)$ and $I_{{\rm{DA}}^{\rm{S},\kappa}}(P)$ (see \autoref{PR5}(ii)). \medskip

\begin{proposition}\label{PR7.2} Given a school choice context $(I, S, \succ, q)$ and $\kappa,\rho \in \{1,\ldots, \vert S\vert \}$ such that $\kappa>\rho $, the following properties hold for every $\geqslant_{\hbox{\tiny{u}}}\,\in \{\geqslant_{\hbox{\tiny{C1}}},\,\geqslant_{\hbox{\tiny{C2}}},\, \geqslant_{\hbox{\tiny{C5}}}, \,\geqslant_{\hbox{\tiny{C6}}}\}$:
\begin{itemize}
\item[{\bf{(i)}}] Each $\rho$-stable mechanism is at least as unstable as ${\rm{DA}}^{\rm{S},\kappa}$ under $\geqslant_{\hbox{\tiny{u}}}$.
\item[{\bf{(ii)}}] If there are schools $\{s_1,\ldots, s_{\rho+1}\}\subseteq S$ such that  $$T_{s_{\rho+1}}\setminus \bigcup_{r=1}^\rho\, T_{s_r}\neq \emptyset,\quad\quad\,\,\mbox{and}\quad\quad\quad \{T_{s_1},\ldots, T_{s_\rho}\}\,\,\mbox{are disjoint sets}, $$
then $\Psi >_{\hbox{\tiny{u}}} {\rm{DA}}^{\rm{S},\kappa}$ for all $\Psi \in \mathscr{S}^\rho$. In particular, when $\{T_s\}_{s\in S}$ are disjoint sets, every $\rho$-stable mechanism is more unstable than ${\rm{DA}}^{\rm{S},\kappa}$ under $\geqslant_{\hbox{\tiny{u}}}$. \medskip 
\end{itemize}
\end{proposition}

\noindent {\emph{Proof.}} {\bf{(i)}} Given $P\in {\mathcal{P}}^n$, Bonkoungou and Nesterov (2023, Theorem 2) ensures that $\vert M_{{\rm{DA}}^k}(P)\vert \leq \vert M_{{\rm{DA}}^\rho}(P)\vert$. By \autoref{PR5}(ii), we have that $I_{\rm{DA}^{\rm{S},\kappa}}(P)=M_{{\rm{DA}}^k}(P)$. and $I_{\rm{DA}^{\rm{S},\rho}}(P)= M_{{\rm{DA}}^\rho}(P)$. Hence, $\vert I_{\rm{DA}^{\rm{S},\kappa}}(P)\vert \leq \vert I_{\rm{DA}^{\rm{S},\rho}}(P)\vert$. Therefore, $\rm{DA}^{\rm{S},\rho} \geqslant_{\hbox{\tiny{C1}}}  \rm{DA}^{\rm{S},\kappa}$. Moreover, \autoref{TH0} and the relationships between the different comparison criteria guarantee that $\Psi \geqslant_{\hbox{\tiny{u}}} {\rm{DA}}^{\rm{S},\kappa}$ for all $\Psi\in {\mathscr{S}}^\rho$ and  under every $\geqslant_{\hbox{\tiny{u}}}\,\in \{\geqslant_{\hbox{\tiny{C1}}},\,\geqslant_{\hbox{\tiny{C2}}},\, \geqslant_{\hbox{\tiny{C5}}}, \,\geqslant_{\hbox{\tiny{C6}}}\}$. \medskip

\noindent {\bf{(ii)}} Fix $\Psi\in {\mathscr{S}}^\rho$ and $h\in T_{s_{\rho+1}}\setminus \bigcup_{r=1}^\rho\, T_{s_r}$. Let $P\in {\mathcal{P}}^n$ be such that $P_{h}:s_1,\ldots, s_\rho, s_{\rho+1},s_0,\ldots$, $P_i:s_r,s_0,\ldots$ for all $i\in T_{s_r}$ and $r\in \{1,\ldots, \rho\}$, and $P_i:s_1,s_0,\ldots$ for all $i\notin \{h\}\cup T_{s_1}\cup\cdots\cup T_{s_\rho}$. Since $\Psi$ is $\rho$-stable, we have that $\Psi_{s_r}(P)=T_{s_r}$ for all $r\in \{1,\ldots, \rho\}$. Hence, $(h,s_{\rho+1})$ is a blocking pair of $\Psi(P)$ at $P$. On the other hand,  ${\rm{DA}}^{{\rm{S},\kappa}}(P)$ is stable at $P$, because no student has more than $\kappa$ acceptable schools. Therefore, item (i) guarantees that $\Psi >_{\hbox{\tiny{C1}}} {\rm{DA}}^{\rm{S},\kappa}$ and $\Psi >_{\hbox{\tiny{C2}}} {\rm{DA}}^{\rm{S},\kappa}$, which imply that $\Psi >_{\hbox{\tiny{C5}}} {\rm{DA}}^{\rm{S},\kappa}$ and $\Psi >_{\hbox{\tiny{C6}}} {\rm{DA}}^{\rm{S},\kappa}$ (see \autoref{F1}). \hfill $\Box$\\

The next result subsumes \autoref{PR7}, \autoref{PR7.2}, and Bonkoungou and Nesterov (2025, Theorem 1) to relate $\kappa$-stable mechanisms and $\rho$-stable mechanisms in terms of their fairness. \medskip\vspace{0.1cm}

\begin{theorem}\label{TH3}
Let $(I,S,q)$ be such that $\vert I\vert > \sum_{s\in S} q_s$. Given $\kappa,\rho \in \{1,\ldots, \vert S\vert\}$ such that $\kappa > \rho$, the following properties are satisfied: 
\begin{itemize}
\item[{\bf{(i)}}] Every $\Phi\in {\mathscr{S}}^\kappa$ is fairer than every  $\Psi\in {\mathscr{S}}^\rho$ under each  $\geqslant_{\hbox{\tiny{u}}}\,\in {\mathcal{F}}_B$.
\item[{\bf{(ii)}}] ${\rm{DA}}^{\rm{S},\kappa}$ is fairer than every $\Psi\in {\mathscr{S}}^\rho$ under each   $\geqslant_{\hbox{\tiny{u}}}\,\in  \{\geqslant_{\hbox{\tiny{C1}}}, \geqslant_{\hbox{\tiny{C2}}}, \geqslant_{\hbox{\tiny{C5}}}, \geqslant_{\hbox{\tiny{C6}}}\}$.
\item[{\bf{(iii)}}] Every $\Phi \in{\mathscr{S}}^\kappa$ is fairer than ${\rm{DA}}^{\rho}$ under each  $\geqslant_{\hbox{\tiny{u}}}\,\in  \{\geqslant_{\hbox{\tiny{C1}}}, \geqslant_{\hbox{\tiny{C2}}}, \geqslant_{\hbox{\tiny{C5}}}, \geqslant_{\hbox{\tiny{C6}}}\}$.\medskip \vspace{0.1cm}
\end{itemize}
\end{theorem}

\noindent {\emph{Proof.}} Items (i) and (ii) are a direct consequence of \autoref{PR7} and \autoref{PR7.2}, respectively. By \autoref{TH0}, ${\rm{DA}}^\kappa \geqslant_{\hbox{\tiny{u}}} \Phi$ for all $\Phi \in {\mathscr{S}}^\kappa$ and $\geqslant_{\hbox{\tiny{u}}}\,\in\, \{\geqslant_{\hbox{\tiny{C1}}}, \geqslant_{\hbox{\tiny{C2}}}\}$. Hence, item (iii) follows from Bonkoungou and Nesterov (2025, Theorem 1) and the relationships between the different comparison criteria (see \autoref{F1}).\hfill $\Box$\\

The following example shows that  ${\rm{DA}}^\rho$ and ${\rm{DA}}^\kappa$ (resp., ${\rm{DA}}^{\rm{S},\rho}$ and ${\rm{DA}}^{\rm{S},\kappa}$) may not be comparable under the criteria in ${\mathcal{F}}_A$.\medskip 

\begin{example}\label{EX2}  Let $(I,S,\succ, q)$ be such that $I=\{1,2,3\}$, $S=\{s_1,s_2,s_3,s_4,s_5\}$, 
$$\succ_{s_1}:1,2,3,\quad\quad \succ_{s_2}:3,2,1,\quad\quad \succ_{s_3}:3,2,1,\quad\quad \succ_{s_4}:1,2,3,\quad\quad \succ_{s_5}:3,1,2,
\quad\quad q_{s}=1,\,\,\forall s\in S.$$ 

If students have preferences $$P_1:s_2,s_1,s_3,s_4,s_5,s_0\quad\quad \quad\quad P_2:s_1,s_2,s_3,s_0,\ldots\quad\quad\quad\quad P_3:s_1,s_2,s_3, s_0,\ldots$$
then ${\rm{DA}}^{1}(P)=[(1,s_2), (2,s_1), (3,s_0)]$ and ${\rm{DA}}^{2}(P)=[(1,s_1), (2,s_0), (3,s_2)]$. It follows that $(3,s_2)$ and $(3,s_3)$ are the only blocking pairs of ${\rm{DA}}^{1}(P)$, while $(2,s_3)$ is the only blocking pair of ${\rm{DA}}^{2}(P)$. Hence, ${\rm{DA}}^{1}$ and ${\rm{DA}}^{2}$ are not comparable under $\geqslant_{\hbox{\tiny{\rm{A1}}}}$, $\geqslant_{\hbox{\tiny{\rm{A2}}}}$, and $\geqslant_{\hbox{\tiny{\rm{A3}}}}$. 

Let $P'=(P'_2, P_{-2})$, where $P'_2:s_1,s_2,s_3,s_4,s_5,s_0$. Then,  ${\rm{DA}}^{1}(P')={\rm{DA}}^{1}(P)$ and ${\rm{DA}}^{2}(P')={\rm{DA}}^{2}(P)$. This implies that $(3,s_2)$ and $(3,s_3)$ are the only blocking pairs of ${\rm{DA}}^{1}(P')$, while $(2,s_3)$, $(2,s_4)$, $(2,s_5)$ are the only blocking pairs of ${\rm{DA}}^{2}(P')$. As a consequence, 
$$
\sum_{i\in I} \vert \widehat{\mathcal{A}}_{{\rm{DA}}^2}(i,P)\vert  < \sum_{i\in I} \vert \widehat{\mathcal{A}}_{{\rm{DA}}^1}(i,P)\vert,\quad\quad 
\sum_{i\in I} \vert \widehat{\mathcal{A}}_{{\rm{DA}}^2}(i,P')\vert  > \sum_{i\in I} \vert \widehat{\mathcal{A}}_{{\rm{DA}}^1}(i,P')\vert.$$

Therefore, ${\rm{DA}}^{1}$ and ${\rm{DA}}^{2}$ are not comparable under $\geqslant_{\hbox{\tiny{\rm{A4}}}}$. Since ${\rm{DA}}^{\rm{S},1}(P)={\rm{DA}}^{\rm{S},1}(P')={\rm{DA}}^1(P)$ and ${\rm{DA}}^{\rm{S},2}(P)={\rm{DA}}^{\rm{S},2}(P')={\rm{DA}}^2(P)$, we also conclude that ${\rm{DA}}^{{\rm{S}}, 1}$ and ${\rm{DA}}^{{\rm{S}}, 2}$ are not comparable under the criteria in ${\mathcal{F}}_A$. Furthermore, these properties and \autoref{TH0} guarantee that no $1$-stable mechanism in comparable with a $2$-stable mechanism under a criterion in ${\mathcal{F}}_A$. \hfill $\Box$\\
\end{example}

\section{Comparing \texorpdfstring{$\mathscr{S}^\kappa$}{S\^{}κ} with immediate acceptance mechanisms}\label{S9}

In this section, we will show that the comparison criteria in ${\mathcal{F}}_B$ make it possible to distinguish each $\kappa$-stable mechanism from the {\bf{immediate acceptance mechanism}} and its truncated versions. 

The immediate acceptance mechanism---denoted by ${\rm{IA}}:{\mathcal{P}}^n\rightarrow {\mathcal{M}}$---generates an individually rational and Pareto efficient matching for each school choice problem $(I, S, \succ, q, P)$ by implementing the following algorithm: 
\begin{itemize}
    \item \emph{Step 1.} Each student $i$ applies to her most preferred acceptable school according to $P_i$, if any. Each school $s \in S$ permanently holds its highest-priority applicants according to $\succ_s$, up to its capacity $q_s$, and rejects all other applicants.

    \item \emph{Step $r > 1$.} Each student who was rejected in Step $r-1$ applies to her most preferred acceptable school among those that have not yet rejected her, if any. Each school $s \in S$ with available seats permanently holds the highest-priority students up to its capacity, and rejects the rest of applicants.

    \item \emph{End.} The algorithm terminates when no student is rejected or no application is made. Students who exhaust all acceptable schools are matched to $s_0$.
\end{itemize}

Let ${\rm{IA}}^\rho:{\mathcal{P}}^n\rightarrow {\mathcal{M}}$ be the {\bf{$\boldsymbol{\rho}$-truncated immediate acceptance mechanism}}. That is, ${\rm{IA}}^\rho(P)$ is the outcome of IA applied to the school choice problem $(I,S,\succ, q,P^\rho)$.\medskip

The next result shows that, for all $\kappa>1$ and $\rho\geq 1$,  each comparison criterion in ${\mathcal{F}}_B$ allows us to distinguish ${\rm{IA}}^\rho$ from {\emph{every}} $\kappa$-stable mechanism in terms of their instability.\footnote{This property does not hold when $\kappa=1$. The Rural Hospital Theorem (Roth (1986)) implies that ${\rm{DA}}^1\equiv {\rm{DA}}^{\rm{S},1}$. Hence, there is only one $1$-stable mechanism. Moreover, it coincides with $\rm{IA}^1$.}\medskip\vspace{0.1cm}

\begin{proposition}\label{PR8} Given $(I, S, \succ, q)$, $\kappa\geq 1$, and $\rho \geq 1$, for every $\geqslant_{\hbox{\tiny{u}}}\,\in {\mathcal{F}}_B$ we have that:
\begin{itemize}
\item[{\bf{(i)}}] ${\rm{IA}}^\rho$ is at least as unstable as each $\kappa$-stable mechanism under $\geqslant_{\hbox{\tiny{u}}}$.
\item[{\bf{(ii)}}] Suppose that $\kappa>1$. If there are schools $s_1, s_2\in S$ such that $$\quad\quad q_{s_1}+q_{s_2}< \vert I\vert,\quad\quad\quad T_{s_2}\setminus T_{s_1}\neq \emptyset,$$ 
then ${\rm{IA}}^\rho$ is more unstable than each $\kappa$-stable mechanism under  $\geqslant_{\hbox{\tiny{u}}}$. In particular, this last property holds as long as $q_{s_1}<q_{s_2}\leq \vert I\vert/2$ for some $s_1,s_2\in S$.\medskip\vspace{0.1cm}
\end{itemize}
\end{proposition}

\noindent {\emph{Proof.}} {\bf{(i)}} Fix $\kappa\geq 1$, $\rho\geq 1$, and $\Phi\in {\mathscr{S}}^\kappa$. Given $i\in I$ and $P_i\in {\mathcal{P}}$, if $s\in \widehat{\mathcal{A}}^+_{\Phi}(i,P_i)$, then there exists $P_{-i}\in {\mathcal{P}}^{n-1}$ such that $(i,s)$ is a blocking pair for $\mu:=\Phi(P_i, P_{-i})$ at $(P_i, P_{-i})$. The $\kappa$-stability of $\Phi$ ensures that $s_0 P^\kappa_i s$, which implies that $s$ is not the best alternative under $P_i$. Let $\widetilde{P}_{-i}:=(\widetilde{P}_j)_{j\in I\setminus \{i\}}\in {\mathcal{P}}^{n-1}$ be such that, for every $j\in I\setminus \{i\}$, $\mu(j)$ is the best alternative under $\widetilde{P}_j$ and the only acceptable one when it is a school. Since ${\rm{IA}}^\rho(P_i, \widetilde{P}_{-i})=\mu$, it follows that $(i,s)$ is a blocking pair for ${\rm{IA}}^\rho(P_i, \widetilde{P}_{-i})$ at $(P_i, \widetilde{P}_{-i})$. Thus, $s\in \widehat{\mathcal{A}}^+_{{\rm{IA}}^\rho}(i,P_i)$. We conclude that ${\rm{IA}}^\rho \geqslant_{\hbox{\tiny{u}}} \Phi$ for all comparison criterion $\geqslant_{\hbox{\tiny{u}}}\,\in {\mathcal{F}}_B$.  \medskip

\noindent {\bf{(ii)}} Fix $\kappa> 1$, $\rho\geq 1$, and $\Phi\in {\mathscr{S}}^\kappa$. Let $h\in T_{s_2}\setminus T_{s_1}$ and $P_{h}:s_1,s_2,s_0,\ldots$. Notice that $\widehat{\mathcal{A}}^+_{\Phi}(h,P_{h})=\emptyset$, because $P^\kappa_{h}=P_{h}$. On the other hand, $\widehat{\mathcal{A}}^+_{{\rm{IA}}^\rho}(h,P_h)$ is non-empty. Indeed, if $P_{-h}=(P_i)_{i\in I\setminus \{h\}}$ is such that $s_1$ is the best alternative under $P_i$ for every $i\in T_{s_1}$, and $s_2$ is the best alternative under $P_i$ for every $i\in I\setminus (T_{s_1}\cup \{h\})$, then $q_{s_1}+q_{s_2}<\vert I\vert$ implies that ${\rm{IA}}^\rho_h(P_h, P_{-h})=s_0$. Hence, $(h,s_2)$ is a blocking pair for ${\rm{IA}}^\rho(P_h, P_{-h})$ at $(P_h, P_{-h})$. In particular, $s_2\in \widehat{\mathcal{A}}^+_{{\rm{IA}}^\rho}(h,P_h)$. Since ${\rm{IA}}^\rho \geqslant_{\hbox{\tiny{u}}} \Phi$ for all  $\geqslant_{\hbox{\tiny{u}}}\,\in {\mathcal{F}}_B$, we conclude that ${\rm{IA}}^\rho >_{\hbox{\tiny{\rm{u}}}} \Phi$ for all  $\geqslant_{\hbox{\tiny{u}}}\,\in {\mathcal{F}}_B$. 

When there are $s_1,s_2\in S$ such that $q_{s_1}<q_{s_2}\leq \vert I\vert/2$, the assumptions imposed in item (ii) hold. Indeed, it is immediate that $q_{s_1}+q_{s_2}<\vert I \vert$. Moreover, as $q_{s_2}>q_{s_1}$, there exists $h\in I$ who ranks among the top $q_{s_2}$ students under $\succ_{s_2}$, but not among the top $q_{s_1}$ students under $\succ_{s_1}$. 
\hfill $\Box$\\

Notice that, for each $(I,S,q)$ such that $\vert I\vert >\sum_{s\in S} q_s$ we can construct a profile of priority orders $\succ$ that satisfies the conditions imposed on \autoref{PR8}(ii).\medskip

Given $(I,S,q)$ such that $\vert I\vert >\sum_{s\in S} q_s$, Bonkoungou and Nesterov (2025, Theorem 2(i)) ensure that, for each $\rho\in \{2,\ldots, \vert S\vert\}$, the mechanism  ${\rm{DA}}^\rho$ is fairer than ${\rm{IA}}^\rho$ under $\geqslant_{\hbox{\tiny{\rm{C2}}}}$.\footnote{Bonkoungou and Nesterov (2025) show that ${\rm{IA}}^\rho >_{\hbox{\tiny{C2}}}  {\rm{DA}}^\rho$ for some contexts $(I,S,\succ,q)$ where $\vert I\vert > \vert S \vert$ and each school has a capacity of one. Their arguments can be readily adapted to general capacities when $\vert I\vert >\sum_{s\in S} q_s$.}  Combining this result with our previous findings allow us to obtain a global comparative of $\kappa$-stable mechanisms with immediate acceptance truncated mechanisms. \medskip

\begin{theorem}\label{TH4} 
Given $(I,S,q)$ such that $\vert I\vert > \sum_{s\in S} q_s$, the following properties hold: 
\begin{itemize}
\item[{\bf{(i)}}] When $\kappa>1$ and $\rho\geq 1$, every $\Phi\in {\mathscr{S}}^\kappa$ is fairer than ${\rm{IA}}^\rho$ under each  $\geqslant_{\hbox{\tiny{u}}}\,\in {\mathcal{F}}_B$.
\item[{\bf{(ii)}}] When $\kappa\geq \rho> 1$, every $\Phi \in {\mathscr{S}}^\kappa$ is fairer than ${\rm{IA}}^{\rho}$ under $\geqslant_{\hbox{\tiny{C2}}}$ and $ \geqslant_{\hbox{\tiny{C6}}}$.\medskip
\end{itemize}
\end{theorem}

\noindent {\emph{Proof.}} {\bf{(i)}} It is a direct consequence of \autoref{PR8}. \medskip

\noindent {\bf{(ii)}} Let $\kappa,\rho\in \{2,\ldots, \vert S\vert\}$ such that $\kappa\geq \rho$. Given $\Phi \in {\mathscr{S}}^\kappa$, \autoref{TH0} and \autoref{TH3}(iii) guarantee that ${\rm{DA}}^\rho \geqslant_{\hbox{\tiny{C2}}}  \Phi$ in every school choice context compatible with $(I,S,q)$. Hence, it follows from Bonkoungou and Nesterov (2025, Theorem 2(i)) that $\Phi$ is fairer than ${\rm{IA}}^\rho$ under $\geqslant_{\hbox{\tiny{C2}}}$. By \autoref{F1}, this last result also holds under $\geqslant_{\hbox{\tiny{C6}}}$. \hfill $\Box$ \\

Bonkoungou and Nesterov (2025, Theorem 2(ii)) show that there are contexts in which ${\rm{IA}}^\kappa$ and ${\rm{DA}}^\kappa$ are not comparable under $\geqslant_{\hbox{\tiny{\rm{C1}}}}$ when $\vert I\vert\geq 7$, $\vert S\vert\geq 5$, and $\kappa>2$. Therefore, when these conditions hold, ${\rm{IA}}^\kappa$ and ${\rm{DA}}^\kappa$ are not comparable under $\geqslant_{\hbox{\tiny{\rm{A1}}}}$, $\geqslant_{\hbox{\tiny{\rm{A2}}}}$, and $\geqslant_{\hbox{\tiny{\rm{A3}}}}$ (see \autoref{F1}). The next example shows that---even with only three students and three schools---there are contexts in which ${\rm{DA}}^2$ cannot be compared with any mechanism ${\rm{IA}}^\rho$ under  $\geqslant_{\hbox{\tiny{\rm{A1}}}}$, $\geqslant_{\hbox{\tiny{\rm{A2}}}}$, and $\geqslant_{\hbox{\tiny{\rm{A3}}}}$.\vspace{0.1cm}  

\begin{example}\label{EX3}  Let $(I,S,\succ, q)$ be a school choice context such that $I=\{1,2,3\}$, $S=\{s_1,s_2,s_3\}$, $$\succ_{s_1}: 1,\ldots,\quad\quad\quad\succ_{s_2}:2,\ldots,\quad\quad\quad\succ_{s_3}:1,3,2,$$ and $q_{s}=1$ for all $s\in S$. Suppose that $P=(P_1,P_2,P_3)\in {\mathcal{P}}^3$ satisfies $$P_1:s_2,s_3,s_1,s_0,\quad\quad\quad\quad P_2:s_2,\ldots,\quad\quad\quad\quad P_3:s_3,s_2,s_1,s_0.$$ 

Since ${\rm{DA}}^2(P)=[(1,s_3), (2,s_2), (3,s_0)]$, it holds that $\widehat{\mathcal{A}}_{\rm{DA}^2}(1,P)=\emptyset$ and $   \widehat{\mathcal{A}}_{\rm{DA}^2}(3,P)=\{s_1\}.$ 

Moreover, ${\rm{IA}}^1(P)= {\rm{IA}}^2(P) = [(1,s_0), (2,s_2), (3,s_3)]$, $$\widehat{\mathcal{A}}_{\rm{IA}^1}(1,P)=\widehat{\mathcal{A}}_{\rm{IA}^2}(1,P)=\{s_1,s_3\}  \quad\quad\mbox{and}\quad\quad \quad\widehat{\mathcal{A}}_{\rm{IA}^1}(3,P)=\widehat{\mathcal{A}}_{\rm{IA}^2}(3,P)=\emptyset.$$
In addition, $
{\rm{IA}}^3(P)= [(1,s_1), (2,s_2), (3,s_3)]$, $\widehat{\mathcal{A}}_{\rm{IA}^3}(1,P)=\{s_3\}$, and $\widehat{\mathcal{A}}_{\rm{IA}^3}(3,P)=\emptyset$. Therefore, for every $\rho\in \{1,2,3\}$,  ${\rm{DA}}^2$ and ${\rm{IA}}^\rho$ cannot be compared under $\geqslant_{\hbox{\tiny{\rm{A1}}}}$, $\geqslant_{\hbox{\tiny{\rm{A2}}}}$, and $\geqslant_{\hbox{\tiny{\rm{A3}}}}$. \hfill $\Box$\\
\end{example}

The following example describes school choice contexts in which ${\rm{DA}}^2$ cannot be compared with any mechanism ${\rm{IA}}^\rho$, where $\rho\in \{1,\ldots, \vert S\vert\}$, under the comparison criterion $\geqslant_{\hbox{\tiny{\rm{A4}}}}$.\medskip 

\begin{example}\label{EX4} Let $(I,S,\succ, q)$ be a school choice context such that $I=\{1,2,3\}$, $S=\{s_1,s_2,s_3,s_4,s_5\}$, $$\succ_{s_1}: 1,\ldots,\quad\quad\succ_{s_2}:2,\ldots,\quad\quad\succ_{s_3}:1,3,2,\quad\quad\succ_{s_4}:2,\ldots,\quad\quad\succ_{s_5}:1,\ldots$$ and $q_{s}=1$ for all $s\in S$. Suppose that $P=(P_1,P_2,P_3)\in {\mathcal{P}}^3$ satisfies $$P_1:s_2,s_3,s_1,s_0,\ldots\quad\quad\quad P_2:s_2,s_4,s_5,\ldots,\quad\quad\quad P_3:s_3,s_2,s_0,\ldots$$ 

Notice that, ${\rm{DA}}^2(P)=[(1,s_3), (2,s_2), (3,s_0)]$, ${\rm{IA}}^1(P)= {\rm{IA}}^2(P) = [(1,s_0), (2,s_2), (3,s_3)],$ and
${\rm{IA}}^3(P)={\rm{IA}}^4(P)={\rm{IA}}^5(P)= [(1,s_1), (2,s_2), (3,s_3)]$. Hence,  
$$\begin{array}{lll}
\widehat{\mathcal{A}}_{\rm{DA}^2}(1,P)=\emptyset,&\quad\quad \widehat{\mathcal{A}}_{\rm{DA}^2}(2,P)=\emptyset,&\quad \quad \widehat{\mathcal{A}}_{\rm{DA}^2}(3,P)=\emptyset,\\
\widehat{\mathcal{A}}_{\rm{IA}^\rho}(1,P)=\{s_1,s_3\}, &\quad \quad
\widehat{\mathcal{A}}_{\rm{IA}^\rho}(2,P)=\emptyset, &\quad\quad
\widehat{\mathcal{A}}_{\rm{IA}^\rho}(3,P)=\emptyset,\quad\quad\forall \rho\in \{1,2\},\\
\widehat{\mathcal{A}}_{\rm{IA}^\rho}(1,P)=\{s_3\}, &\quad \quad
\widehat{\mathcal{A}}_{\rm{IA}^\rho}(2,P)=\emptyset, &\quad\quad
\widehat{\mathcal{A}}_{\rm{IA}^\rho}(3,P)=\emptyset,\quad\quad\forall \rho\in \{3,4,5\}.
\end{array}
$$

Therefore, $$
\sum_{i\in I} \vert \widehat{\mathcal{A}}_{{\rm{DA}}^2}(i,P)\vert  < \sum_{i\in I} \vert \widehat{\mathcal{A}}_{{\rm{IA}}^\rho}(i,P)\vert,\quad\quad\forall \rho\in \{1,2,3,4,5\}.$$

Alternatively, consider the preference profile $P'=(P_1,P_2,P'_3)$, where $P'_3: s_3,s_2,s_1,s_4,s_5,s_0$. Since ${\rm{DA}}^2(P')={\rm{DA}}^2(P)$ and ${\rm{IA}}^\rho(P')={\rm{IA}}^\rho(P)$ for all $\rho\in \{1,2,3,4, 5\}$, we have that  
$$\begin{array}{lll}
\widehat{\mathcal{A}}_{\rm{DA}^2}(1,P')=\emptyset,&\quad\quad \widehat{\mathcal{A}}_{\rm{DA}^2}(2,P')=\emptyset,&\quad \quad \widehat{\mathcal{A}}_{\rm{DA}^2}(3,P')=\{s_1,s_4,s_5\},\\
\widehat{\mathcal{A}}_{\rm{IA}^\rho}(1,P')=\{s_1,s_3\}, &\quad \quad
\widehat{\mathcal{A}}_{\rm{IA}^\rho}(2,P')=\emptyset, &\quad\quad
\widehat{\mathcal{A}}_{\rm{IA}^\rho}(3,P')=\emptyset,\quad\quad\forall \rho\in \{1,2\},\\
\widehat{\mathcal{A}}_{\rm{IA}^\rho}(1,P')=\{s_3\}, &\quad \quad
\widehat{\mathcal{A}}_{\rm{IA}^\rho}(2,P')=\emptyset, &\quad\quad
\widehat{\mathcal{A}}_{\rm{IA}^\rho}(3,P')=\emptyset,\quad\quad\forall \rho\in \{3,4,5\}.
\end{array}
$$
Therefore, $$
\sum_{i\in I} \vert \widehat{\mathcal{A}}_{{\rm{DA}}^2}(i,P')\vert  > \sum_{i\in I} \vert \widehat{\mathcal{A}}_{{\rm{IA}}^\rho}(i,P')\vert,\quad\quad\forall \rho\in \{1,2,3,4,5\}.$$
We conclude that, for every $\rho\in \{1,2,3,4,5\}$,  ${\rm{DA}}^2$ and ${\rm{IA}}^\rho$ cannot be compared under $\geqslant_{\hbox{\tiny{\rm{A4}}}}$.\hfill $\Box$\\
\end{example}

\section{Concluding remarks}\label{S10}

In this paper, we have studied the extent of instability in constrained school choice. Our results ensure that, under many comparison criteria, ${\rm{DA}}^{\rm{S},\kappa}$ minimizes instability within the class of $\kappa$-stable mechanisms, while ${\rm{DA}}^\kappa$ maximizes it (\autoref{TH0}). Moreover, the school-optimal $\kappa$-stable mechanism is fairer than the student-optimal $\kappa$-stable mechanism under the criteria in ${\mathcal{F}}_A\cup {\mathcal{F}}_C$ as long as there are more students than available seats (\autoref{TH1}), and there is an inverse relationship between instability and manipulability (\autoref{TH2}). From a global perspective, in markets with more students than available seats, an increase in the number of schools that students can list reduces the instability of truncated stable mechanisms under multiple criteria in ${\mathcal{F}}_B\cup {\mathcal{F}}_C$ (\autoref{TH3}). Moreover, when $\kappa>1$, the immediate acceptance mechanism and its truncated versions induce more instability than any $\kappa$-stable mechanism under the criteria in ${\mathcal{F}}_B$ (\autoref{TH4}). 

As a matter for future research, it would be interesting to extend our analysis to school choice markets with distributional constraints (see Bir\'o et al. (2010), Goto et al. (2017), Kamada and Kojima (2017, 2024)) or affirmative action policies (see Abdulkadiro\u{g}lu (2005), Kojima (2012), Hafalir, Yenmez, and Yildirim (2013)). In these settings, various notions of stability proposed in the literature allow for the existence of justify envy, provided that its elimination would violate some distributional constraint or be incompatible with an affirmative action goal. Therefore, it might be interesting to examine how these notions of weak stability, and the mechanisms that implement them, are affected by a restriction on the number of schools that students may report.\\

\newpage

{\small{

\section*{Appendix}

We will describe a school choice problem where the 11 regions determined in \autoref{F3} are non-empty.  Let $(I,S,\succ, q, P)$ be such that $I=\{1,\ldots, 26\}$ and $S=\{s_1,\ldots, s_{17}\}$. Assume that each school has capacity one and that priority orders and preferences satisfy
\begin{eqnarray*}
\succ_{s_1}:2,1,\ldots\quad\quad\quad\quad & P_{1}: s_1,s_2,\ldots\\
\succ_{s_2}:1,2,\ldots\quad\quad\quad\quad  & P_{2}: s_2,s_1,\ldots \\
\noalign{\vspace{-0.3cm}\centerline{\rule{0.8\linewidth}{0.4pt}}}
\succ_{s_3}:4,3,\ldots\quad\quad\quad\quad  & P_{3}: s_3,s_4,\ldots\\
\succ_{s_4}:3,4,\ldots\quad\quad\quad\quad  & P_{4}: s_4,s_3,\ldots\\
\noalign{\vspace{-0.3cm}\centerline{\rule{0.8\linewidth}{0.4pt}}}
\succ_{s_5}:5,6,7,\ldots\quad\quad\quad\,  & \quad\,\, P_{5}: s_1,s_6,s_5,\ldots\\
\succ_{s_6}:7,5,6,\ldots\quad\quad\quad\,  & \quad\,\, P_{6}: s_1,s_5,s_0,\ldots\\
\quad\quad\quad\,  & \quad\, \, P_{7}: s_1,s_5,s_6,\ldots\\
\noalign{\vspace{-0.3cm}\centerline{\rule{0.8\linewidth}{0.4pt}}}
\succ_{s_7}:8,11,9,10,\ldots\quad\, & \quad\, \quad\,\, P_{8}: s_9,s_7,s_8,s_0,\ldots\\
\succ_{s_8}:10,8,9,11,\ldots\quad\, & \quad\, \quad\,\,  P_{9}: s_7,s_8,s_9,s_0,\ldots\\
\succ_{s_9}:11,9,8,10,\ldots\quad\, & \quad\, \quad P_{10}: s_7,s_8,s_9,s_0,\ldots\\
\quad\,\,  & \quad\quad  P_{11}: s_7,s_9,s_8,s_0\ldots\\
\noalign{\vspace{-0.3cm}\centerline{\rule{0.8\linewidth}{0.4pt}}}
\succ_{s_{10}}:12,15,13,14,\ldots\,  & \quad  \quad\, \quad\,\, P_{12}: s_{12},s_{10},s_{11},s_0,\ldots\\
\succ_{s_{11}}:14,12,13,15,\ldots\,  & \quad  \quad\, \,  \quad\,\,  P_{13}: s_{10},s_{11},s_{12},s_0,\ldots\\
\succ_{s_{12}}:15,13,12,14,\ldots\,  & \quad \quad\,  \quad\,\,  P_{14}: s_{10},s_{11},s_{12},s_0,\ldots\\
\,  & \quad \quad\,  \quad  P_{15}: s_{10},s_{12},s_{11},s_0\ldots\\
\noalign{\vspace{-0.3cm}\centerline{\rule{0.8\linewidth}{0.4pt}}}
\succ_{s_{13}}:16,15,14,\ldots\quad\,\,\,  & \,\,\,\, \quad P_{16}: s_{13},s_{12},s_1,\ldots\\
\,  &  \quad\, \quad  \, \,\, P_{17}: s_{1},s_{2},s_{13},s_0,\ldots\\
\noalign{\vspace{-0.3cm}\centerline{\rule{0.8\linewidth}{0.4pt}}}
\succ_{s_{14}}:18, 21, 20,\ldots\quad\,\,\,\,  & \,\,\,\, \quad\,\, P_{18}: s_{1},s_{2},s_{14},s_0\ldots\\
\succ_{s_{15}}:19, 20, 21,\ldots\quad\,\,\,\,  & \,\,\,\, \quad\,\,\, P_{19}: s_{1},s_{2},s_{15},s_0,\ldots \\
\,  &  \quad\, \, \,\, \,\, \, \, \, \, P_{20}: s_{14},s_{15},s_{2},s_0,\ldots \\
\,  &  \quad\, \, \,\, \,\, \, \, \, \, P_{21}: s_{15},s_{14},s_{2},s_0,\ldots \\
\noalign{\vspace{-0.3cm}\centerline{\rule{0.8\linewidth}{0.4pt}}}
\succ_{s_{16}}:22, 26, 25,\ldots\quad\,\,\,\,  & \,\,\,\, \quad\,\, P_{22}: s_{1},s_{2},s_{16},s_0\ldots\\
\succ_{s_{17}}:23, 24, 25,\ldots\quad\,\,\,\,  & \,\,\,\, \quad\,\,\, P_{23}: s_{1},s_{2},s_{17},s_0,\ldots \\
\,  &  \quad\, \, \,\, \,\, \, \,\,\, P_{24}: s_{16},s_{17},s_{2},s_0,\ldots \\
\,  &  \quad\, \, \,\, \,\, \, \,\,\,  P_{25}: s_{17},s_{16},s_{2},s_0,\ldots \\
\,  &  \quad\, \, \,\, \, \,\,\, P_{26}: s_{1},s_{2},s_{16},s_0,\ldots 
\end{eqnarray*}

\newpage

Notice that, the ``subproblems'' highlighted above do not affect one another in determining the stable matchings (even though they are not disjoint). Hence, it is not difficult to verify that the student-optimal $2$-stable matching of $(I,S,\succ, q,P)$ is given by
\begin{eqnarray*}
\quad\quad  {\rm{DA}}^{2}(P)\,=\,  [(1,s_1), (2,s_2), (3,s_3), (4,s_4),(5,s_6), (6,s_5), (7,s_0),  (8,s_9), (9,s_0), (10,s_8),(11,s_7),\quad\quad\quad\quad \\
 \quad  \quad  (12,s_{12}), (13,s_0),  (14,s_{11}), (15,s_{10}), (16,s_{13}), (17,s_0),  (18,s_{0}), (19,s_0), (20,s_{14}), (21,s_{15}), \\
   (22,s_{0}), (23,s_0), (24,s_{16}), (25,s_{17}), (26,s_{0})],
 \end{eqnarray*}
 while the school-optimal $2$-stable matching is characterized by
 \begin{eqnarray*}
\quad {\rm{DA}}^{\rm{S}, 2}(P)\,= \, [(1,s_2), (2,s_1), (3,s_4), (4,s_3),(5,s_6), (6,s_5), (7,s_0),  (8,s_7), (9,s_0),  (10,s_8),(11,s_9), \quad\quad\quad\quad\\
 \quad\quad   (12,s_{10}), (13,s_0),  (14,s_{11}), (15,s_{12}),  (16,s_{13}), (17,s_0), (18,s_{0}), (19,s_0), (20,s_{15}), (21,s_{14}), \\
(22,s_{0}), (23,s_0), (24,s_{17}), (25,s_{16}), (26,s_{0})].
\end{eqnarray*}
Moreover, the following matching is also $2$-stable in $(I,S,\succ, q, P)$, 
 \begin{eqnarray*}
\quad\mu\,= \, [(1,s_1), (2,s_2), (3,s_4), (4,s_3),(5,s_6), (6,s_5), (7,s_0),  (8,s_9), (9,s_0),  (10,s_8),(11,s_7), \quad\quad\quad\quad \\
 \quad\quad\quad\quad\quad\quad\quad\quad    (12,s_{10}), (13,s_0),  (14,s_{11}), (15,s_{12}),  (16,s_{13}), (17,s_0), (18,s_{0}), (19,s_0), (20,s_{14}), (21,s_{15}), \\
(22,s_{0}), (23,s_0), (24,s_{17}), (25,s_{16}), (26,s_{0})].
\end{eqnarray*}

Since the student-optimal stable matching of $(I,S,\succ, q,P)$ is given by
 \begin{eqnarray*}
\quad\quad\,\,\, {\rm{DA}}(P)\,= \, [(1,s_1), (2,s_2), (3,s_3), (4,s_4),(5,s_5), (6,s_0), (7,s_6),  (8,s_7), (9,s_0),  (10,s_8),(11,s_9),\quad\quad\quad\quad \\
 \quad\quad\quad \,\,\,  (12,s_{10}), (13,s_0),  (14,s_{11}), (15,s_{12}),  (16,s_{13}), (17,s_0), (18,s_{14}), (19,s_{15}), (20,s_{0}), (21,s_{0}), \\
 \quad\quad\quad  \quad (22,s_{16}), (23,s_{17}), (24,s_{0}), (25,s_{0}), (26,s_{0})],
\end{eqnarray*}
we have that ${\rm{DA}}_{s_0}(P)= \{6, 9,13,17, 20, 21, 24, 25, 26\}$. \medskip 

Let $\Phi:{\mathcal{P}}^{26}\rightarrow {\mathcal{M}}$ be a $2$-stable mechanism such that $\Phi(P)=\mu$. Since a student who leaves unassigned due to the truncation of preferences can block all $2$-stable mechanisms (\autoref{PR1}), it follows from \autoref{TH0} and the definition of $\geqslant_{\hbox{\tiny{A3}}}$ that 
$$\{7,18,19,22,23\}\subseteq  I_{{\rm{DA}}^{\rm{S}, 2}}(P) \subseteq  I_{\Phi}(P) \subseteq I_{{\rm{DA}}^{2}}(P)\subseteq {\rm{DA}}^{2}_{s_0}(P)= \{7,18,19,22,23\}\cup  \{9,13,17,26\} .$$

Notice that, student $9$ can only block $\Phi(P)$ and ${\rm{DA}}^2(P)$, because $s_9$ is the only acceptable school outside her top 2 and ${\rm{DA}}^{\rm{S},2}_{s_9}(P)=11\succ_{s_9} 9 $. Analogously, student 13 can only block ${\rm{DA}}^2(P)$, as $s_{12}$ is the only acceptable school outside her top 2 and ${\rm{DA}}^{\rm{S},2}_{s_{12}}(P)= \Phi_{s_{12}}(P)=15\succ_{s_{12}} 13$. Moreover, student $17$ cannot block any $2$-stable matching, because $s_{13}$ is always matched with student 16, who has the highest priority under $\succ_{s_{13}}$. Since student $26$ can block every $2$-stable mechanism by forming a pair with $s_{16}$, we have that
$$\begin{array}{lll}
 I_{{\rm{DA}}^{\rm{S}, 2}}(P)&=& \{7,18,19,22,23,26\},\\
  I_{\Phi}(P)&=&\{7, 9, 18, 19, 22, 23,26\},\\
 I_{{\rm{DA}}^{2}}(P)&=&\{7,9,13, 18, 19, 22, 23,26\}.
 \end{array}
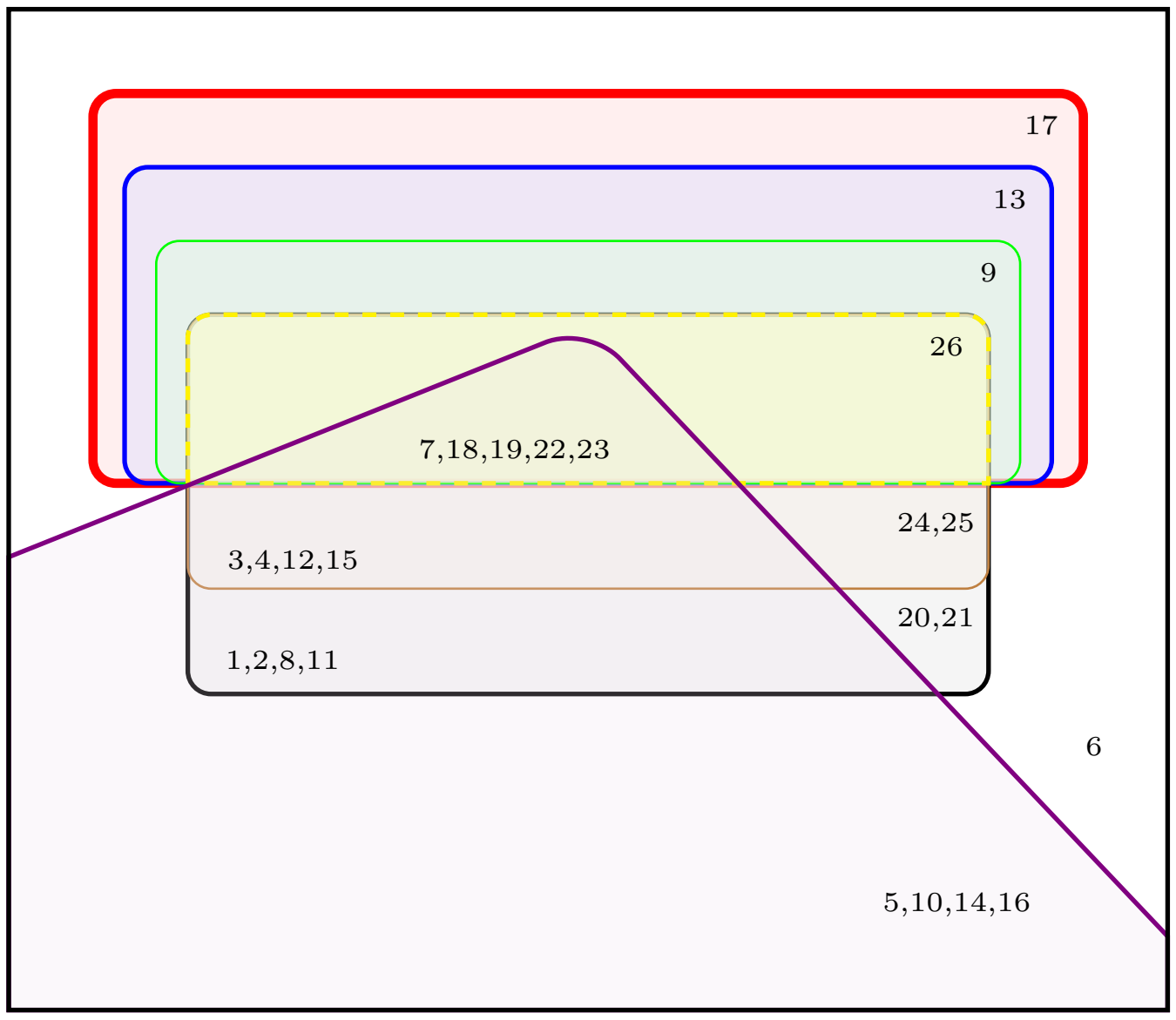
 $$ 
 
 \newpage
 
\begin{center}
\begin{tikzpicture}[ scale=0.8,
    node distance=3cm,
    every node/.style={font=\large}
]
\draw[draw=red, fill={rgb:red,2.5;white,18}, fill opacity=0.5, line width=2pt, rounded corners=5pt] (0.3,-0.3) rectangle (9.7,-4);
\draw[draw=blue, fill={rgb:blue,2.5;white,18}, fill opacity=0.5, line width=1pt, rounded corners=5pt] (0.6,-1) rectangle (9.4,-4);
\draw[draw=black, fill={rgb:black,2.5;white,18}, fill opacity=0.3, line width=1pt, rounded corners=5pt] (1.2,-2.4) rectangle (8.8,-6);
\draw[draw=brown, fill={rgb:brown,2.5;white,18}, fill opacity=0.5, line width=0.5pt, rounded corners=5pt]  (1.2,-2.4) rectangle (8.8,-5);
\draw[draw=green, fill={rgb:green,2.5;white,18}, fill opacity=0.5, line width=0.5pt, rounded corners=5pt]  (0.9,-1.7) rectangle (9.1,-4);
\draw[draw=yellow, fill={rgb:yellow,2.5;white,10}, fill opacity=0.5, line width=1pt, dashed]
    (1.2,-4) 
    {[rounded corners=5pt] -- (1.2,-2.4) -- (8.8,-2.4)} 
    {[sharp corners] -- (8.8,-4)} 
    -- cycle;
\draw[draw=violet, fill={rgb:violet,2.5;white,18}, fill opacity=0.2, line width=1pt] (-0.5,-4.7) {[rounded corners=10pt]-- (5,-2.5)} -- (10.5,-8.3) -- (10.5,-9) -- (-0.5,-9) -- cycle;
\draw[line width=1pt] (-0.5,0.5) rectangle (10.5,-9);
\node (B) at (2.1,-5.7) {{\tiny{1,2,8,11}}};
\node (C) at (2.2,-4.75) {{\tiny{3,4,12,15}}};
\node (C1) at (4.3,-3.7) {{\tiny{7,18,19,22,23}}};
\node (C2) at (8.3,-4.4) {{\tiny{24,25}}};
\node (C3) at (8.3,-5.3) {{\tiny{20,21}}};
\node (C5) at (9.8,-6.5) {{\tiny{6}}};
\node (D1) at (8.4,-2.7) {{\tiny{26}}};
\node (E) at (8.8,-2) {{\tiny{9}}};
\node (F) at (9,-1.3) {{\tiny{13}}};
\node (G) at (9.3,-0.6) { {\tiny{17}}};
\node (X) at (8.5,-8) {{\tiny{5,10,14,16}}};

\end{tikzpicture}
\end{center}

\vspace{0.7cm}

Recall that, given an arbitrary $2$-stable mechanism $\Psi$, $M_\Psi(P)\cap \Psi_{s_0}(P)=M_{{\rm{DA}}^{2}}(P)$ (Pathak and S\"{o}nmez (2013), Sirguiado (2024)). Moreover, as a consequence of the Rural Hospital Theorem (Roth (1986)), a student $i$ such that $\Psi_i(P)\neq s_0$ manipulates $\Psi$ at $P$ if and only if $\Psi_i(P)\neq {\rm{DA}}_i^2(P)$. Hence, as \autoref{PR5} ensures that $M_{{\rm{DA}}^{2}}(P) =I_{{\rm{DA}}^{\rm{S},2}}(P)$, we have that $$
\begin{array}{lll}
 M_{{\rm{DA}}^{2}}(P) &=& \{7,18,19,22,23,26\},\\
M_{\Phi}(P)&=&\{3,4,7, 12, 15, 18,19, 22, 23, 24, 25,26\},\\
 M_{{\rm{DA}}^{\rm{S}, 2}}(P)&=&\{1,2,3,4,7,8,11, 12,  15, 18,19, 20, 21, 22, 23, 24, 25,26\}.
\end{array}
 $$

Therefore, the 11 regions highlighted in \autoref{F3} are non-empty for $(I,S,\succ, q, P)$.\medskip

}}

\end{document}